\documentclass[11pt]{article}
\usepackage[a4paper,top=24mm,bottom=25mm,left=26mm,right=26mm]{geometry}
\usepackage[T1]{fontenc}
\usepackage{lmodern,amsmath,amssymb,amsthm,mathtools,microtype,enumitem}
\usepackage{xcolor}
\newcommand{\new}[1]{{\color{black}#1}}

\usepackage{graphicx}
\usepackage[colorlinks=true,linkcolor=blue!37!black,urlcolor=blue!50!black,citecolor=blue!37!black]{hyperref}
\hypersetup{
  pdftitle={Optimal finite-length scaling for Reed-Muller codes on the BEC},
  pdfauthor={Hamed Hassani, Shrinivas Kudekar, Marco Mondelli, R\"udiger Urbanke},
  bookmarksnumbered=true}
\setlist{nosep,topsep=.35em}
\allowdisplaybreaks[2]
\newtheorem{theorem}{Theorem}[section]
\newtheorem{lemma}[theorem]{Lemma}
\newtheorem{proposition}[theorem]{Proposition}
\newtheorem{corollary}[theorem]{Corollary}
\theoremstyle{definition}
\newtheorem{definition}[theorem]{Definition}

\newcommand{\RM}{\mathrm{RM}}
\newcommand{\Var}{\operatorname{Var}}
\newcommand{\Cov}{\operatorname{Cov}}
\newcommand{\supp}{\operatorname{supp}}
\newcommand{\BEC}{\mathrm{BEC}}
\numberwithin{equation}{section}
\newcommand{\authoremail}[1]{\href{mailto:#1}{\nolinkurl{#1}}}
\title{Optimal finite-length scaling for\\Reed-Muller codes on the BEC}
\author{Hamed Hassani\thanks{University of Pennsylvania, Philadelphia, USA. \authoremail{hassani@seas.upenn.edu}}\quad
  Shrinivas Kudekar\thanks{\authoremail{kudekar@gmail.com}}\quad
  Marco Mondelli\thanks{Institute of Science and Technology Austria (ISTA), Klosterneuburg, Austria. \authoremail{marco.mondelli@ist.ac.at}}\quad
  R\"udiger Urbanke\thanks{EPFL, Lausanne, Switzerland. \authoremail{ruediger.urbanke@epfl.ch}}}
\date{\number\day\ \ifcase\month\or January\or February\or March\or April\or
  May\or June\or July\or August\or September\or October\or November\or
  December\fi\ \number\year}
\makeatletter
\renewcommand{\@maketitle}{%
  \begin{center}
    {\LARGE\bfseries\@title\par}\vspace{.7em}
    {\large\@author\par}\vspace{.45em}
    {\normalsize\@date\par}
  \end{center}}
\makeatother
\begin{document}
\maketitle

\begin{abstract}
Reed--Muller (RM) codes achieve capacity on the binary erasure channel
(BEC), but how quickly their rate can approach capacity as the blocklength
grows has remained open. This speed is measured by the scaling
exponent~\(\mu\): at a fixed error probability, the gap to capacity of a
code of length \(N\) decays as \(N^{-1/\mu}\). The optimal value is
\(\mu=2\), attained by random linear codes. We prove that RM codes achieve
a scaling exponent arbitrarily close to two under maximum a posteriori
(MAP) decoding: for every \(\mu>2\), when an RM code of fixed rate \(R\in (0, 1)\) is
transmitted over the BEC with erasure probability \(1-R-N^{-1/\mu}\), the
MAP decoder recovers the correct codeword with probability tending to one. This shows that the gap to capacity at any fixed
error probability scales as \(N^{-1/2+o(1)}\), proving that RM codes are optimal
also at finite blocklengths.
Earlier work showed that the block error probability of RM codes has a
transition of almost optimal width, but did not locate it relative to
capacity. In contrast, we are able to locate it through bounding the variance of the EXIT function by
\(N^{-1+o(1)}\). The proof
proceeds by induction along the Plotkin decomposition, and its key step uses
Fourier analysis to show that the two component codes are only weakly
correlated, since their EXIT functions cross \(1/2\) at locations farther
apart than the widths of their transitions. When the rate tends to zero or
one, the same variance bound still gives a polynomial gap to capacity, thus proving a
conjecture of B{\l}asiok, Lou, Rosen and Sudan.
\end{abstract}

\section{Introduction}\label{sec:intro}
Reed--Muller (RM) codes, introduced by Muller and Reed in
1954~\cite{muller,reed}, are among the oldest and most extensively studied
families of error-correcting codes. The code \(\RM(m,r)\) consists of the
evaluations of all \(m\)-variate polynomials of degree at most \(r\) over
\(\mathbb F_2\) at the \(N=2^m\) points of \(\mathbb F_2^m\); it has
dimension \(K=\sum_{j=0}^r\binom mj\) and rate \(R_{m,r}=K/N\). Whether RM
codes achieve the capacity of binary memoryless symmetric (BMS) channels
was a long-standing question~\cite{exitbec,asy}, which has been settled
only recently. The first result at constant rate was obtained on the binary erasure
channel (BEC) by Kudekar et al.~\cite{exitbec}, who proved that RM codes
achieve capacity at every rate in \((0,1)\) under maximum a posteriori (MAP)
decoding. Their argument rests on symmetry alone: combining sharp-threshold
results for monotone Boolean functions with the area theorem for extrinsic
information transfer (EXIT) functions, they showed that every sequence of
codes with a doubly transitive permutation group achieves capacity on the
BEC under bit-MAP decoding, and they deduced the block-error result for RM
codes from their additional symmetries. Previously, capacity on the BEC was
known only at very low and very high rates~\cite{asw}, a range later
extended in~\cite{ss20,bhss22}; alternative ways to pass from bit to block
erasure probability are given in~\cite{kkmpu16,psz}.

On the binary symmetric channel, H\k{a}z{\l}a, Samorodnitsky and Sberlo
combined the result of~\cite{exitbec} with a hypercontractive
inequality~\cite{sam20} to show that RM codes of any
positive rate correct a constant fraction of random errors, albeit at rates
bounded away from capacity~\cite{hss21}. For general BMS channels, Reeves
and Pfister proved that the bit error probability vanishes at every rate
below capacity~\cite{reeves-pfister}, and Abbe and Sandon proved the same
for the block error probability~\cite{abbe-sandon};
see~\cite{as-camellia,assv} for alternative proofs of the bit-error result.
Abbe and Ye showed that a closely related ``twin'' of the RM code achieves
capacity on every BMS channel~\cite{abbe-ye}, and Pfister and Reeves gave a
unified treatment of these results~\cite{pr}.

Capacity results concern the limit of infinite blocklength. At any finite
blocklength, a code must operate at some distance from capacity, and it is
natural to ask how quickly this gap can shrink as the blocklength grows.
This trade-off is captured by the \emph{scaling exponent}: a family of
codes has scaling exponent \(\mu\) if, at a fixed error probability, its
gap to capacity decays as \(N^{-1/\mu}\), so that operating at gap
\(\Delta\) requires a blocklength of order \(\Delta^{-\mu}\). Classical results of Dobrushin~\cite{dobrushin} and
Strassen~\cite{strassen}, later refined in the finite-blocklength analysis
of Polyanskiy, Poor and Verd\'u~\cite{ppv}, show that, at any fixed error
probability below \(1/2\), no family of codes can have \(\mu<2\), and that
\(\mu=2\) is attained by random linear codes. On the BEC
with erasure probability \(p\), the lower bound can be seen as follows: a code sending \(K\) bits of information cannot be decoded when fewer than \(K\) bits are
received, and by the central limit theorem this happens with probability
tending to \(1/2\) if \(K\) is within \(o(\sqrt N)\) of the expected number
\(N(1-p)\) of received bits; hence, at any fixed error probability below
\(1/2\), the gap \(1-p-K/N\) must be at least of order \(N^{-1/2}\). For
polar codes~\cite{arikan} under successive cancellation decoding, the
scaling exponent on the BEC is approximately
\(3.63\)~\cite{hau,mhu-unified}, and polar codes with large kernels
approach the optimal value \(\mu=2\), both on the BEC~\cite{large-kernel}
and on general BMS channels~\cite{gry}. By contrast, the scaling exponent of RM codes has remained open. 

The characterization of the scaling exponent is also relevant in practice. Many applications, such as
low-latency and machine-type communications, rely on short packets, so what
matters is not only capacity itself but how close to it one can operate at a
given blocklength~\cite{durisi}. In this regime, RM codes perform
remarkably well. Empirical evidence on the BEC shows that, under MAP
decoding, the block error probability of short RM codes is very close to
that of random codes~\cite{didier}, and that RM codes
outperform polar codes of the same length and rate~\cite{mhu}. Mondelli, Hassani and Urbanke observed that the
minimum distance of RM codes, which prevents them from attaining the error
exponent of random codes under MAP decoding, does not rule out RM codes achieving the scaling exponent of random codes~\cite[footnote~2]{mhu}. The question was raised
in~\cite[\S7]{asw} and~\cite[\S V]{abbe-ye}, and optimal scaling is
described as the expected behavior in the survey~\cite{asy}. 
Fazeli et al.\ noted that no bound on the scaling exponent of RM codes
was known~\cite[\S1.1]{large-kernel}. More recently, B{\l}asiok,
Lou, Rosen and Sudan conjectured that RM codes have a polynomial gap to
capacity on the BEC, uniformly over all orders~\cite[Conjecture~14]{blrs},
and showed that this would yield efficient algorithms for noisy \(k\)-XOR
on explicit expanders with polynomially many constraints.

The main progress towards this question is due to Hassani et
al.~\cite{hkopu}. Strengthening a result of Tillich and Z\'emor~\cite{tz},
they showed that, for RM codes whose rates converge to a limit in
\((0,1)\), the block error probability under MAP decoding rises from
\(\delta\) to \(1-\delta\) within a window of erasure probabilities of width
\(O(N^{-1/2+\kappa})\), for any fixed \(\delta\in(0,1/2)\) and
\(\kappa>0\). Since no code has a window of width \(o(N^{-1/2})\), this is
almost optimal. As they emphasized, however, the width of the transition
says nothing about its location, and the capacity proofs locate the
transition only up to an error that decays logarithmically in \(N\), or
even more slowly~\cite{hkopu,blrs}. A transition of width \(N^{-1/2}\)
centered at \(1-R_{m,r}-1/\log N\), for instance, is consistent with both
results, yet at a fixed error probability it gives a gap of order
\(1/\log N\), which corresponds to no finite scaling exponent at all.
Indeed, to the best of our knowledge, not even a polynomial gap to capacity
was known for RM codes before this work; see the discussion
in~\cite{blrs}.

\subsection{Main result}
We resolve this open question: RM codes achieve a scaling exponent
arbitrarily close to two on the BEC. We prove this by locating the
transition to within \(N^{-1/2+o(1)}\) of capacity. If \(p^*_{m,r}(\delta)\)
denotes the largest erasure probability at which the block error probability
under MAP decoding is at most \(\delta\), Theorem~\ref{thm:main} shows that
\[
 1-R_{m,r}-p^*_{m,r}(\delta)=N^{-1/2+o(1)}
\]
for every fixed \(\delta\in(0,1/2)\), along every sequence of RM codes whose
blocklength tends to infinity and whose rates converge to a limit in
\((0,1)\). This implies that the
blocklength needed to communicate reliably at gap \(\Delta\) to capacity
grows as \(\Delta^{-2+o(1)}\). Therefore, RM codes
are optimal not only asymptotically but also at finite blocklength.

We also resolve the conjecture of B{\l}asiok et al.\ mentioned
above~\cite[Conjecture~14]{blrs}, which states that RM codes have a polynomial
gap to capacity holding for all orders at once: for some \(\gamma>0\),
the MAP decoder succeeds with probability tending to one at erasure
probability \(\max\{0,1-R_{m,r}-N^{-\gamma}\}\), uniformly in
\(0\le r\le m\), so that the rate may even tend to zero or one. In particular, we prove that
 this statement holds for every \(\gamma<\Gamma\approx0.388\), and for
 every \(\gamma<1/2\) as long as the order does not exceed \(m/2\) by more than
 \(o(m)\), see Corollary~\ref{cor:all-orders}.

\subsection{Overview of the approach}
Consider the decoding of a single bit as the erasure probability of the BEC grows from \(0\) to \(1\).
To follow all erasure probabilities at once, we couple them: each
coordinate \(j\in \{1, \ldots, N\}\) receives an independent random variable
\(U_j\), uniformly distributed on \([0,1]\), and at erasure probability \(p\)
we erase the coordinates \(j\) with \(U_j\le p\). For each
fixed \(p\), the coordinates are thus erased independently with probability
\(p\), as on the \(\BEC(p)\). As \(p\) grows, the coordinates are
erased one at a time, in increasing order of the \(U_j\), and a
coordinate erased for some \(p\) remains erased for every larger \(p\). Now
pick a coordinate \(i\) uniformly at random, and ask whether
the bit at coordinate \(i\) can be recovered from the received symbols at the other
coordinates. Since the set of these symbols shrinks as \(p\) grows, once
this bit is undetermined, it remains so. The \emph{extrinsic threshold}
\(T\) is the value of \(p\) at which this bit first becomes undetermined by
the symbols received at the other coordinates. By construction, the bit at coordinate \(i\) cannot be recovered from the other symbols
at erasure probability \(p\) precisely when \(T\le p\), and the probability of this event,
\(h(p)=\Pr(T\le p)\), is the EXIT function of the code~\cite{akt}, see Lemma~\ref{lem:area}. The EXIT function also gives
the bit error probability of MAP decoding: the bit at coordinate \(i\) is lost when, in
addition, its own symbol is erased, which happens independently with
probability \(p\), so the bit error probability equals \(p\,h(p)\). 

The
area theorem~\cite{akt,exitbec} gives that \(\int_0^1h(p)\,dp=R\) for every
binary linear code of rate \(R\) or, equivalently, that
\(\mathbb ET=1-R\). What distinguishes good codes is how tightly \(T\) concentrates around its
mean, as measured by \(\Var T\). By Chebyshev's inequality, for every
\(\Delta>0\),
\[
 h(1-R-\Delta)\le\frac{\Var T}{\Delta^2}
 \qquad\text{and}\qquad
 1-h(1-R+\Delta)\le\frac{\Var T}{\Delta^2}.
\]
This means that the EXIT function rises from \(\varepsilon\) to \(1-\varepsilon\)
within a window of width \(2(\Var T/\varepsilon)^{1/2}\) centered at
\(1-R\). Thus, the variance of $T$ controls width of the
transition and, therefore, the speed at which the capacity is reached. In particular, the bound \(\Var T\le N^{-1+o(1)}\) makes the bit
error probability vanish for a gap to capacity of order \(N^{-1/\mu}\) with \(\mu>2\). A
weight-enumerator estimate of Abbe and Sandon~\cite{abbe-sandon}, in the
form given by Pfister and Reeves~\cite{pr}, then extends the result to the
block error probability. We note that the decay rate of \(N^{-1}\) for $\Var T$ is the best
possible: by~\eqref{eq:rank-variance}, every binary linear code of rate
\(R\) has \(\Var T\ge R(1-R)/(N+1)\).

The core of the paper is the bound on \(\Var T\). Like the recent capacity
proofs for BMS channels~\cite{reeves-pfister,abbe-sandon,pr}, it relies on
the recursive structure of RM codes, but the quantity we propagate through
the recursion is a second-order one: the variance of the extrinsic
threshold. We argue by induction on \(m\), using the Plotkin decomposition
\(C=\RM(m,r)=\{(a,a+b):a\in A,\ b\in B\}\), where
\(A=\RM(m-1,r)\) and \(B=\RM(m-1,r-1)\). By interpolating between identical and independent
erasure patterns on the two halves, we show that the threshold \(T_C\) of
\(C\) is at least as concentrated as the average \((T_A+T_B)/2\) of the
thresholds of \(A\) and \(B\), evaluated on a common erasure pattern, up to an
explicit remainder (Lemma~\ref{lem:midpoint}):
\[
 \Var T_C\le\tfrac14\bigl(\Var T_A+\Var T_B\bigr)
            +\tfrac12\Cov(T_A,T_B)+\text{(remainder)} .
\]
If the covariance were negligible, the variance would roughly halve each
time the blocklength doubles, which is exactly the rate \(N^{-1}\). The
heart of the argument is therefore a bound on \(\Cov(T_A,T_B)\).

Here we use that \(T_A\) and \(T_B\) have different means: since
\(B\subsetneq A\), we have \(\mathbb ET_A=1-R_A<1-R_B=\mathbb ET_B\). We clip
each threshold to a window around its mean, so that the window of \(T_A\)
ends at some \(p\) and the window of \(T_B\) starts at some
\(q>p\). The clipped threshold of \(A\) is then determined by the values of
the \(U_j\) below \(p\), and that of \(B\) by the values above \(q\). Hence the
two interact only through the erasure patterns of the \(\BEC(p)\) and the
\(\BEC(q)\), i.e., through the sets of coordinates erased by these two channels, and their
covariance equals that of their conditional expectations \(f_A\) and \(f_B\)
given these patterns (Lemma~\ref{lem:windows}). Each pattern is a vector of
independent biased bits, so \(f_A\) and \(f_B\) can be expanded in the
corresponding Fourier--Walsh bases, whose elements are products of centered
and normalized bits over subsets \(S\) of coordinates. The two patterns are
coupled coordinate by coordinate: a coordinate erased by the \(\BEC(p)\) is also
erased by the \(\BEC(q)\), and the two indicators have correlation \(\rho<1\),
which depends only on \(p\) and \(q\). Across the two patterns, basis
elements indexed by different subsets are uncorrelated, while those indexed
by the same subset \(S\) have correlation \(\rho^{|S|}\). Therefore
\[
 \Cov(f_A,f_B)=\sum_{S\neq\varnothing}\rho^{|S|}\,\widehat{f_A}(S)\,
 \widehat{f_B}(S),
\]
where \(\widehat{f_A}(S)\) and \(\widehat{f_B}(S)\) are the Fourier
coefficients of \(f_A\) and \(f_B\), and high degrees contribute little. We control the low degrees by combining a fourth-moment
estimate of hypercontractive type with the fact that, by symmetry, every
coordinate is equally likely to be the one that triggers the threshold.
For orders close to \(m/2\), the two means are close, but far enough apart to
allow a slowly growing Fourier cutoff. For orders above \(m/2\), with
\(r/m\) bounded away from \(1/2\), the thresholds sit at erasure probabilities that tend to zero, where the
fourth-moment estimate degrades; there we use the linear symmetries of RM
codes to show that the Fourier supports of the relevant functions rarely
overlap, an idea reminiscent of global hypercontractivity~\cite{kllm}.
Orders below \(m/2\) follow by duality, and a weighted induction combines
all orders into the desired bound on the variance. 

\section{Setup}\label{sec:model}
Throughout, \(\log\) denotes the natural logarithm, \(\log_2\) the base-two
logarithm, and entropies are in bits. For positive quantities \(a\) and \(b\),
we write \(a\sim b\) if \(a/b\to1\), and \(a\asymp b\) if \(a/b\) is bounded
above and below by positive constants.

\paragraph{Erasure model.}
Let \(D\) be a binary linear code of length \(n\) and rate \(R_D\). A
codeword \(X\) is chosen uniformly from \(D\) and transmitted over the binary
erasure channel \(\BEC(p)\), which erases each coordinate independently with
probability \(p\) and delivers the other coordinates without error. Throughout
the paper, we realize the channels \(\BEC(p)\), \(0\le p\le1\), on a single
probability space described as follows. Let \(U_1,\dots,U_n\) be independent random variables,
uniformly distributed on \([0,1]\) and independent of \(X\). For
\(p\in[0,1]\), coordinate \(j\) is erased if \(U_j\le p\), so that the channel
output
\(Y(p)=(Y_1(p),\dots,Y_n(p))\) is
\[
 Y_j(p)=\begin{cases}\ast, & U_j\le p,\\ X_j, & U_j>p.\end{cases}
\]
For each fixed \(p\), the events \(\{U_j\le p\}\) are independent and have
probability \(p\), so \(Y(p)\) has exactly the law of the output of the
\(\BEC(p)\). As \(p\) grows from \(0\) to \(1\), the coordinates are erased one
at a time, in increasing order of the \(U_j\), and a coordinate erased for
some \(p\) remains erased for every larger \(p\). A subscript \(p\), as in
\(\Pr_p\), \(\mathbb E_p\) and \(\Var_p\), refers to a single erasure probability \(p\): the
erasure set \(E\) then has independent Bernoulli(\(p\)) coordinates, as for the
\(\BEC(p)\). Without a subscript, \(\Pr\), \(\mathbb E\) and \(\Var\) refer to
the variables \(U_1,\dots,U_n\), which couple all erasure probabilities.

\paragraph{MAP decoding.}
For \(E\subseteq[n]\), let
\(D[E]=\{a\in D:\supp(a)\subseteq E\}\) be the subcode supported on \(E\). If
\(E\) is the set of erased coordinates, two codewords agree on all received
coordinates if and only if their difference lies in \(D[E]\). Hence the
codewords consistent with the output form the coset \(X+D[E]\), and, since
\(X\) is uniform, its posterior law is uniform on this coset. In particular,
whether the output determines \(X\), or a given bit \(X_i\), depends only on
which coordinates are erased, and not on the transmitted codeword. Let
\(P_{\rm block}(p)\) be the probability that \(Y(p)\) does not determine \(X\),
that is, that \(D[E]\ne\{0\}\), and let \(P_{\rm bit}(p)\) be the probability
that \(Y(p)\) does not determine \(X_i\) for a uniformly chosen coordinate
\(i\). These are the block and bit error probabilities of MAP decoding, where
we count it as an error whenever the output does not determine the transmitted
codeword (respectively, the chosen bit) uniquely. Since the posterior law of \(X\) is uniform on
\(X+D[E]\), the conditional entropy of \(X\) given the output equals
\(\log_2|D[E]|\). Its expectation is \(H(X\mid Y(p))\), and we write
\(f_D(p)=H(X\mid Y(p))/n\) for the conditional entropy per coordinate.

\paragraph{Recovering a bit from the other coordinates.}
The main object of the
paper ignores the symbol at a coordinate \(i\) and asks whether \(X_i\) can be
recovered from the symbols at the other coordinates. Let \(E\subseteq[n]\setminus\{i\}\) be the set of
erased coordinates other than \(i\). The received symbols outside
\(E\cup\{i\}\) fail to determine \(X_i\) precisely when two codewords agree on
all of them but differ at \(i\). The difference of two such codewords is a
codeword \(a\) with \(a_i=1\) whose support outside \(i\) is contained in \(E\).
Conversely, if such a codeword \(a\) exists, then, for every codeword \(x\),
the codewords \(x\) and \(x+a\) agree on all received symbols and differ at
\(i\). Hence \(X_i\) cannot be decoded from the other coordinates, that is,
from the symbols received outside \(E\cup\{i\}\), exactly when \(E\) belongs to
the family of sets
\[
 \Omega_{D,i}=\{E\subseteq[n]\setminus\{i\}:\exists\,a\in D,\
                 a_i=1,\ \supp(a)\setminus\{i\}\subseteq E\}.
\]
This family is increasing: if \(E\in\Omega_{D,i}\) and \(E\subseteq E'\), then
\(E'\in\Omega_{D,i}\), since erasing more symbols cannot make \(X_i\)
recoverable. Consequently, once \(X_i\) cannot be decoded from the other
coordinates, the same holds for every larger \(p\).

\begin{definition}[Extrinsic threshold]\label{def:exit}
For a coordinate \(i\in[n]\) and \(p\in[0,1]\), let
\(E(p)=\{j\ne i:U_j\le p\}\) be the set of coordinates other than \(i\) that are
erased by the \(\BEC(p)\). The \emph{extrinsic threshold} of \(i\) is
\[
 T_{D,i}=\min\{p\in[0,1]:E(p)\in\Omega_{D,i}\},
\]
with \(T_{D,i}=1\) if no such \(p\) exists. We write \(T_D=T_{D,i}\) for a
coordinate \(i\) chosen uniformly at random from \([n]\), independently of
\(U_1,\dots,U_n\), and \(V_D=\Var(T_D)\). Probabilities and expectations
involving \(T_D\) are taken over both the choice of \(i\) and \(U_1,\dots,U_n\).
\end{definition}

In words, \(T_{D,i}\) is the erasure probability at which the channel first
destroys the information about \(X_i\) carried by the other coordinates: for
\(0\le p<1\), we have \(T_{D,i}\le p\) if and only if the output \(Y(p)\),
with the symbol at \(i\) removed, does not determine \(X_i\). The threshold is
a function of \((U_j)_{j\ne i}\) only; it depends neither on the
transmitted codeword nor on \(U_i\). Since \(E(p)\) is a
\(\BEC(p)\) erasure set on the coordinates other than \(i\), we have, for
\(0\le p<1\),
\[
 \Pr(T_{D,i}\le p)=\Pr(E(p)\in\Omega_{D,i})=\Pr\nolimits_p(E\in\Omega_{D,i}).
\]

\paragraph{EXIT function.}
Let \(h_{D,i}(p)=H(X_i\mid Y_{\sim i}(p))\), where \(Y_{\sim i}(p)\) is the
output with the symbol at \(i\) removed, and let \(h_D\) be its average over
\(i\), the extrinsic information transfer (EXIT) function of \(D\). The next
lemma restates classical facts about EXIT functions on the BEC in terms of the
extrinsic threshold: the EXIT function is the distribution function of
\(T_D\), and \(T_D\) has mean \(1-R_D\).

\begin{lemma}[EXIT and area identities]\label{lem:area}
For \(0<p<1\), \(h_{D,i}(p)=\Pr_p(E\in\Omega_{D,i})\) and
\begin{align}
 h_D(p)&=\Pr(T_D\le p), & P_{\rm bit}(p)&=p\,h_D(p).\label{eq:bit-exit}\\
 f_D(p)&=\int_0^p h_D(q)\,dq=\mathbb E(p-T_D)_+, &
 \mathbb ET_D&=1-R_D .\label{eq:area}
\end{align}
Here \(x_+=\max(x,0)\).
\end{lemma}
\begin{proof}
The family \(\Omega_{D,i}\) coincides with the set \(\Omega_i\)
of~\cite[Def.~2]{exitbec}, which consists of the erasure patterns that prevent
the recovery of \(X_i\) from the other coordinates. Hence the identity
\(h_{D,i}(p)=\Pr_p(E\in\Omega_{D,i})\) is~\cite[Prop.~4(a)]{exitbec}, and the
identity \(P_{\rm bit}(p)=p\,h_D(p)\) is~\cite[Eq.~(3)]{exitbec}.

For the identity \(h_D(p)=\Pr(T_D\le p)\), the display preceding the lemma
gives \(h_{D,i}(p)=\Pr(T_{D,i}\le p)\) for every \(i\). Averaging over \(i\),
which is uniform and independent of \(U_1,\dots,U_n\), gives the claim.

For the first identity in~\eqref{eq:area}, \cite[Prop.~1]{exitbec} states
that, if each coordinate \(j\) is erased independently with its own
probability \(p_j\), then \(h_{D,j}\) is the partial derivative of
\(H(X\mid Y)\) with respect to \(p_j\). Setting \(p_j=p\) for all \(j\), the
chain rule gives \(\frac{d}{dp}H(X\mid Y(p))=\sum_jh_{D,j}(p)=n\,h_D(p)\).
Since \(H(X\mid Y(0))=0\), integration gives \(f_D(p)=\int_0^ph_D(q)\,dq\).
Moreover, \((p-T_D)_+=\int_0^p\mathbf 1_{\{T_D\le q\}}\,dq\). Taking
expectations, exchanging expectation and integral, and using
\(h_D(q)=\Pr(T_D\le q)\), we obtain \(\mathbb E(p-T_D)_+=\int_0^ph_D(q)\,dq\).

Finally, every coordinate is erased at \(p=1\), so \(H(X\mid Y(1))=H(X)\) and
\(f_D(1)=R_D\). Letting \(p\to1\) in the first identity of~\eqref{eq:area}
gives \(\mathbb E(1-T_D)=R_D\), that is, \(\mathbb ET_D=1-R_D\). This is the
area theorem~\cite{akt}, \cite[Prop.~4(c)]{exitbec}.
\end{proof}

\section{Main results}\label{sec:results}
Let \(C_{m,r}=\RM(m,r)\) be the code obtained from the evaluation of all multilinear
polynomials of degree at most \(r\) on \(\mathbb F_2^m\). Its length is
\(N=2^m\), and its rate is
\[
 R_{m,r}=2^{-m}\sum_{j=0}^r\binom mj.
\]

Our main result bounds the variance of the extrinsic threshold of RM codes
at every length and order, and deduces that, at rates bounded away from zero
and one, the gap to capacity at a fixed block error probability is
\(N^{-1/2+o(1)}\).

\begin{theorem}[Optimal scaling of RM codes on the BEC]\label{thm:main}
Let \(m\ge1\) and \(0\le r\le m\), and consider the code \(\RM(m,r)\) transmitted over the
\(\BEC(p)\). Let \(V_{m,r}\) be the variance of its extrinsic threshold
(Definition~\ref{def:exit}), let \(P_{\rm bit}(p)\) and \(P_{\rm block}(p)\)
be its bit and block error probabilities under MAP decoding, and let
\(\pi_{m,r}=2^{-m}\binom mr\).
\begin{enumerate}[label=\textup{(\roman*)}]
\item For each
\(0<\epsilon<1\) there is a constant \(C_\epsilon\) such that, for all
\(m\ge1\) and \(0\le r\le m\),
\[
 V_{m,r}\le C_\epsilon N^{-1+\epsilon}\sqrt{\pi_{m,r}} .
\]
\item For every \(\mu>2\), both \(P_{\rm bit}(1-R_{m,r}-N^{-1/\mu})\) and
\(P_{\rm block}(1-R_{m,r}-N^{-1/\mu})\) tend to zero as \(m\to\infty\),
uniformly over orders whose rates lie in a fixed compact subinterval of
\((0,1)\).
\item Fix \(0<\delta<1/2\) and let
\(p^*_{m,r}(\delta)=\max\{p\in[0,1]:P_{\rm block}(p)\le\delta\}\).
Along every sequence with \(m\to\infty\) and \(R_{m,r}\to R_\infty\in(0,1)\),
\[
 1-R_{m,r}-p^*_{m,r}(\delta)=N^{-1/2+o(1)} .
\]
\end{enumerate}
\end{theorem}

Unlike parts~(ii) and~(iii) of Theorem~\ref{thm:main}, which concern rates
bounded away from zero and one, the variance bound in part~(i) holds at every
order. Combined with a bound on the number of codewords of low
weight~\cite{kkmpu16}, it gives a polynomial gap to capacity that holds uniformly
over all orders, including sequences whose rates tend to zero or one. This
resolves the conjecture of B{\l}asiok, Lou, Rosen and
Sudan~\cite[Conjecture~14]{blrs}.
\new{The exponent of part~(iii) is retained as long as the order does not
exceed \(m/2\) by more than \(o(m)\). For higher orders the exponent is
smaller, since passing from bits to blocks then loses a factor
\(2^{2r-m+o(m)}\).}

\begin{corollary}[Polynomial gap uniform over all orders]\label{cor:all-orders}
\new{Let
\[
 \Gamma=1-\frac34\log_2\Bigl(\frac{1+2^{4/3}}{2}\Bigr)\approx0.388 .
\]
For every \(0<\gamma<\Gamma\), the block error probability at
\(p=(1-R_{m,r}-N^{-\gamma})_+\) tends to zero uniformly over \(0\le r\le m\).
Moreover, for every
\(0<\gamma<1/2\) and every sequence \(\eta_m\to0\), the block error
probability at the same \(p\) tends to zero uniformly over
\(0\le r\le(1/2+\eta_m)m\).}
\end{corollary}

The power \(N^{-1}\) in Theorem~\ref{thm:main}(i) cannot be improved, as shown
by the following lower bound, which holds for every binary linear code.

\begin{proposition}[Lower bound on the variance]\label{prop:lower}
Every binary linear code \(D\) of length \(N\) satisfies
\begin{equation}\label{eq:rank-variance}
 V_D\ge\frac{R_D(1-R_D)}{N+1}.
\end{equation}
\end{proposition}

\begin{proof}
Let \(i\) be the uniformly random coordinate in the definition of \(T_D\).
Given \(i\), the \(N-1\) variables \(U_k\), \(k\ne i\), are independent and
uniform, so they are almost surely distinct. They determine two independent
random objects: their sorted values \(U_{(1)}<\dots<U_{(N-1)}\), whose law
does not depend on \(i\), and the order in which the coordinates other than
\(i\) are erased as \(p\) grows from \(0\) to \(1\), which is uniformly
random. The \(k\)-th coordinate in this order is erased at \(p=U_{(k)}\).

Let \(J\) be the number of erasures after which \(X_i\) can no longer be
decoded from the other coordinates, that is, the smallest \(j\) such that the set of the first
\(j\) coordinates in the order belongs to \(\Omega_{D,i}\). We set \(J=0\) if
\(X_i\) cannot be decoded even before any erasure, and \(J=N\) if it can
always be decoded. Membership in \(\Omega_{D,i}\) depends only on which
coordinates are erased, so \(J\) is a function of \(i\) and of the order
alone, and it is independent of the sorted values. Thus \(X_i\) can no longer
be decoded exactly when the \(J\)-th coordinate in the order is erased, that
is, at \(p=U_{(J)}\). Hence \(T_D=U_{(J)}\), with the conventions
\(U_{(0)}=0\) and \(U_{(N)}=1\).

The \(j\)-th smallest of \(N-1\) independent uniform variables has the Beta
distribution with parameters \(j\) and \(N-j\), whose mean is \(j/N\) and
whose variance is \((j/N)(1-j/N)/(N+1)\). Since \(J\) is independent of the sorted values, conditionally on
\(J\) the threshold \(T_D\) has mean \(J/N\) and variance
\((J/N)(1-J/N)/(N+1)\). In particular, \(\mathbb EJ=N\,\mathbb ET_D=N(1-R_D)\)
by~\eqref{eq:area}. The law of total variance gives
\[
 V_D=\frac{\mathbb E[(J/N)(1-J/N)]}{N+1}+\frac{\Var(J)}{N^2}.
\]
Since \(\mathbb EJ/N=1-R_D\), we have
\(\mathbb E[(J/N)(1-J/N)]=R_D(1-R_D)-\Var(J)/N^2\), and therefore
\[
 (N+1)V_D=R_D(1-R_D)+\frac{\Var(J)}{N}\ge R_D(1-R_D). \qedhere
\]
\end{proof}

Proposition~\ref{prop:lower} also shows that Theorem~\ref{thm:main}(i) fails
for \(\epsilon=0\). For \(r=\lfloor m/2\rfloor\) the rate
tends to \(1/2\), so~\eqref{eq:rank-variance} gives
\(V_{m,r}\ge(1/4+o(1))/N\). On the other hand, \(\pi_{m,r}=O(m^{-1/2})\) by
Stirling's formula, so with \(\epsilon=0\) the bound of
Theorem~\ref{thm:main}(i) would give \(V_{m,r}=O(N^{-1}m^{-1/4})\), which contradicts the lower bound.

\section{Proof of the main results}\label{sec:proofs}
This section proves Theorem~\ref{thm:main} and Corollary~\ref{cor:all-orders}.
Section~\ref{sec:decoding} proves parts~(ii) and~(iii) of
Theorem~\ref{thm:main}, which concern the bit and block error probabilities,
assuming the variance bound of Theorem~\ref{thm:main}(i)\new{, and outlines the
proof of Corollary~\ref{cor:all-orders}, which is given in
Appendix~\ref{app:decoding}}. The remaining subsections prove this variance bound
by induction on \(m\), using the Plotkin decomposition
\[
 C=\{(a,a+b):a\in A,\ b\in B\}
\]
of \(C=\RM(m,r)\), \(1\le r<m\), where \(A=\RM(m-1,r)\) and
\(B=\RM(m-1,r-1)\). The proof of the variance bound proceeds as follows.
\begin{itemize}
\item Section~\ref{sec:midpoint} bounds the variance \(V_C\) of the extrinsic
threshold \(T_C\) of \(C\) (Definition~\ref{def:exit}) in terms of the
variances \(V_A\) and \(V_B\) of the extrinsic thresholds \(T_A\) and \(T_B\) of
\(A\) and \(B\), and of their covariance \(\Cov(T_A,T_B)\), where \(T_A\) and
\(T_B\) are computed from the same erasures (Lemma~\ref{lem:midpoint}).
\item Section~\ref{sec:windows} develops the tools to bound
\(\Cov(T_A,T_B)\). Fix \(0<p<q<1\), and let \(F\) be a random variable that
depends only on \((\min(U_j,p))_j\) and \(G\) one that depends only on
\((\max(U_j,q))_j\). Lemma~\ref{lem:windows} shows that \(\Cov(F,G)\) depends
only on the conditional expectations of \(F\) and \(G\) given the sets of
coordinates erased by the \(\BEC(p)\) and by the \(\BEC(q)\), respectively,
and expresses it in terms of the Fourier coefficients of these conditional
expectations. Lemmas~\ref{lem:endpoint-drops}--\ref{lem:overlap-fourth} bound
the Fourier coefficients of low degree of the conditional expectation of an
extrinsic threshold, clipped to an interval, given the set of erased
coordinates.
\item Sections~\ref{sec:central} and~\ref{sec:deviation} use these tools to
derive a recurrence for the variance in two regimes: for orders close to
\(m/2\) (Lemma~\ref{lem:central}), and for orders that are a fixed fraction
\(\alpha\in(1/2,1)\) of \(m\) (Lemma~\ref{lem:deviation}).
\item Section~\ref{sec:recursion} combines the two recurrences with duality
and with a crude bound for very high orders into a single induction over all
orders (Lemma~\ref{lem:uniformvariance}), which proves
Theorem~\ref{thm:main}(i).
\end{itemize}

\subsection{From the variance bound to the error probabilities}\label{sec:decoding}

\begin{proof}[Proof of Theorem~\ref{thm:main}(ii) and (iii), assuming Theorem~\ref{thm:main}(i)]
\emph{Bit error probability.} Fix \(\Delta>0\) and let
\(p=1-R_{m,r}-\Delta\ge0\). By the EXIT identity~\eqref{eq:bit-exit},
\(P_{\rm bit}(p)=p\Pr(T\le p)\), where \(T\) is the extrinsic threshold of
\(\RM(m,r)\). Since \(\mathbb ET=1-R_{m,r}\) by~\eqref{eq:area}, the event
\(\{T\le p\}\) means that \(T\) falls at least \(\Delta\) below its mean, and
Chebyshev's inequality together with Theorem~\ref{thm:main}(i) gives, for
every \(0<\epsilon<1\),
\begin{equation}\label{eq:weighted-bit}
 P_{\rm bit}(p)\le p\,\frac{V_{m,r}}{\Delta^2}
       \le C_\epsilon\,p\,N^{-1+\epsilon}\sqrt{\pi_{m,r}}\,\Delta^{-2}.
\end{equation}
Now fix \(\mu>2\) and a compact interval \([a,b]\subset(0,1)\), and take
\(\Delta=N^{-1/\mu}\). Once \(N^{-1/\mu}\le1-b\), every order with
\(R_{m,r}\in[a,b]\) has \(p\ge0\). Choose \(0<\epsilon<1-2/\mu\). Since
\(p\le1\) and \(\pi_{m,r}\le1\), \eqref{eq:weighted-bit} gives
\[
 P_{\rm bit}(1-R_{m,r}-N^{-1/\mu})\le C_\epsilon N^{-(1-\epsilon-2/\mu)}.
\]
The right side does not depend on \(r\) and tends to zero as \(m\to\infty\),
which proves the statement of part~(ii) on the bit error probability.

\emph{Block error probability.} A block error occurs exactly when the erasures
cover the support of some nonzero codeword, and then no bit in that support
can be decoded. Fix \(W\ge1\), and let \(A_w\) be the number of codewords of
weight \(w\). By the union bound, the probability that the erasures cover some
nonzero codeword of weight at most \(W\) is at most
\(\sum_{1\le w\le W}A_wp^w\), since a fixed codeword of weight \(w\) is covered
with probability \(p^w\). Otherwise, a block error leaves more than \(W\) bits
that cannot be decoded. The expected number of such bits is
\(NP_{\rm bit}(p)\), so, by Markov's inequality, this happens with probability
at most \(NP_{\rm bit}(p)/W\). Hence
\begin{equation}\label{eq:weight-split}
 P_{\rm block}(p)\le \sum_{1\le w\le W}A_wp^w+\frac{N}{W}P_{\rm bit}(p).
\end{equation}

It remains to choose \(W\) and to show that both terms tend to zero for
orders with \(R_{m,r}\in[a,b]\). Since \(R_{m,r}\) is the probability that a
binomial random variable with parameters \(m\) and \(1/2\) is at most \(r\),
Hoeffding's inequality gives
\[
 R_{m,r}\le e^{-(m-2r)^2/(2m)}\quad\text{if }2r<m,\qquad
 1-R_{m,r}\le e^{-(m-2r)^2/(2m)}\quad\text{if }2r>m.
\]
As \(a\le R_{m,r}\le b\), it follows that \(|m-2r|=O(\sqrt m)\). For such
orders and a fixed \(p_0\in(0,1)\), a weight-enumerator estimate of Abbe and
Sandon~\cite[proof of Lemma~9]{abbe-sandon}, stated by Pfister and
Reeves~\cite[Lem.~23, Eq.~(7)]{pr}, gives
\[
 \sum_{1\le w\le W}A_wp_0^w=o(1)\qquad\text{for }W=2^{m-\sqrt m\log_2m}.
\]
We apply it with \(p_0=1-a\): every erasure probability
\(p=1-R_{m,r}-N^{-1/\mu}\) that we consider is at most \(1-a\), and the sum is
increasing in \(p\), so the first term of~\eqref{eq:weight-split} tends to
zero. For the second term, the bound on the bit error probability gives
\[
 \frac NW\,P_{\rm bit}(p)\le 2^{\sqrt m\log_2m}\,C_\epsilon N^{-(1-\epsilon-2/\mu)}
 =C_\epsilon N^{-(1-\epsilon-2/\mu)+o(1)},
\]
since \(2^{\sqrt m\log_2m}=N^{o(1)}\). The right side tends to zero because
\(1-\epsilon-2/\mu>0\). Both terms therefore tend to zero along every sequence of orders whose rates lie in
\([a,b]\), hence uniformly over such orders. This proves the statement of
part~(ii) on the block error probability.

\emph{Part~(iii).} The block error probability \(P_{\rm block}(p)\) is a
nondecreasing polynomial in \(p\) that vanishes at \(p=0\), so
\(p^*_{m,r}(\delta)\) is well defined. Since \(R_{m,r}\to R_\infty\in(0,1)\),
the rates eventually lie in a compact subinterval of \((0,1)\), and part~(ii)
gives \(P_{\rm block}(1-R_{m,r}-N^{-1/\mu})\le\delta\) for all large \(m\).
Hence \(1-R_{m,r}-p^*_{m,r}(\delta)\le N^{-1/\mu}\).

For the converse, recall that \(\RM(m,r)\) has \(2^{NR_{m,r}}\) codewords. If
fewer than \(NR_{m,r}\) symbols are received, the codewords take at most
\(2^{NR_{m,r}-1}\) distinct values on the received coordinates. Two distinct
codewords then agree on all received coordinates, so the output does not
determine the transmitted codeword. Hence \(P_{\rm block}(p)\) is at least the
probability that fewer than \(NR_{m,r}\) symbols are received. Take
\(p=1-R_{m,r}-t/\sqrt N\) for a fixed \(t>0\). The number of received symbols
is binomial with mean \(N(1-p)=NR_{m,r}+t\sqrt N\) and variance \(Np(1-p)\),
and \(p(1-p)\to R_\infty(1-R_\infty)\). By the central limit theorem, the
probability that fewer than \(NR_{m,r}\) symbols are received tends to
\(\Phi(-t/\sqrt{R_\infty(1-R_\infty)})\), where \(\Phi\) is the standard normal
distribution function. Since \(\Phi(0)=1/2>\delta\), we can choose \(t>0\) so
small that this limit exceeds \(\delta\). Then
\(P_{\rm block}(1-R_{m,r}-t/\sqrt N)>\delta\) for all large \(m\), and, since
\(P_{\rm block}\) is nondecreasing, \(p^*_{m,r}(\delta)<1-R_{m,r}-t/\sqrt N\).
Combining the two bounds, we obtain, for all large \(m\),
\[
 tN^{-1/2}\le 1-R_{m,r}-p^*_{m,r}(\delta)\le N^{-1/\mu}.
\]
Taking logarithms and letting \(\mu\downarrow2\) proves part~(iii).
\end{proof}

\new{The proof of Corollary~\ref{cor:all-orders} is given in
Appendix~\ref{app:decoding}. The idea is to apply~\eqref{eq:weight-split} with
a threshold \(W\) that depends on the order, and to count the codewords of
weight at most \(W\) with the bound of~\cite[Lemma~5]{kkmpu16}. For orders above
\(m/2\), the factor \(N/W\) is large, but it is compensated by the small factors
\(p\le1-R_{m,r}\) and \(\sqrt{\pi_{m,r}}\) in~\eqref{eq:weighted-bit}: the product of the
three factors can be bounded by \(N^{1-2\Gamma+o(1)}\), and this is where the condition
\(\gamma<\Gamma\) of the corollary comes from.}

\subsection{Bounding the variance via the Plotkin decomposition}\label{sec:midpoint}

For \(1\le r<m\), the code \(C=\RM(m,r)\) has the Plotkin decomposition
\[
 C=\{(a,a+b):a\in A,\ b\in B\},\qquad
 A=\RM(m-1,r),\quad B=\RM(m-1,r-1).
\]
The number \(|C|\) of codewords of \(C\) is \(|A|\,|B|\), where \(|A|\) and
\(|B|\) are the numbers of codewords of \(A\) and \(B\). Since \(C\) also has
twice the length of \(A\) and \(B\), we have \(R_C=(R_A+R_B)/2\). By the area identity~\eqref{eq:area},
\(T_C\) therefore has the same mean as the average \((T_A+T_B)/2\). Since
\(\Var(T_A+T_B)=V_A+V_B+2\Cov(T_A,T_B)\), the variance of this average is
\[
 \Var\Bigl(\frac{T_A+T_B}{2}\Bigr)=\frac14\Var(T_A+T_B)
 =\frac14(V_A+V_B)+\frac12\Cov(T_A,T_B).
\]
If \(V_C\) were at most this variance and the covariance were negligible,
each step of the Plotkin decomposition would double the length and halve the
variance, so that the variance would decay like \(N^{-1}\), the rate in
Theorem~\ref{thm:main}(i). The next lemma shows that \(V_C\) is indeed at most
the variance of the average, up to an error term, provided that \(T_A\) and
\(T_B\) are computed at the same coordinate and from the same variables
\(U_j\). We note that this result holds for any nested binary linear codes
\(B\subseteq A\) of length \(n\), with \(C=\{(a,a+b):a\in A,\ b\in B\}\).

\begin{lemma}[One-step variance bound]\label{lem:midpoint}
Let \(T_A\) and \(T_B\) be computed at the same uniformly random coordinate
\(i\in[n]\) and from the same variables \(U_j\), \(j\ne i\), and for
\(u,v\in[0,1]\) put
\[
 M(p;u,v)=\min\{(p-u)_+,(v-p)_+\},\qquad
 J(u,v)=\int_0^1[M(p;u,v)-p(1-p)]_+\,dp .
\]
Then
\begin{equation}\label{eq:mid-var}
 V_C\le \tfrac14(V_A+V_B)+\tfrac12\Cov(T_A,T_B)+\mathbb E J(T_A,T_B).
\end{equation}
\end{lemma}

\begin{proof}
Recall from Section~\ref{sec:model} that, for a code \(D\), \(f_D(p)\) is the
conditional entropy of a uniformly random codeword of \(D\) given the output
of the \(\BEC(p)\), divided by the length of \(D\). Since \(C\) has length
\(2n\), this conditional entropy is \(2nf_C(p)\) for \(C\), and it is
\(nf_A(p)\) and \(nf_B(p)\) for \(A\) and \(B\). We first introduce an interpolation procedure that bounds \(f_C(p)\) for
each fixed \(p\) in terms of \(f_A(p)\) and \(f_B(p)\), and then integrate over
\(p\) to bound \(V_C\).

Fix \(0<p<1\). For \(j\in[n]\), the \(j\)-th pair of a codeword \((a,a+b)\) of
\(C\) consists of its symbols at coordinates \(j\) and \(n+j\), namely its left
symbol \(L_j=a_j\) and its right symbol \(R_j=a_j+b_j\). Consider first the
channel that, independently for each pair, erases both of its symbols with
probability \(p\) and none of them otherwise. Then both halves of \(C\) are
erased on the same set \(E\subseteq[n]\) of erased pairs, which contains each
pair independently with probability \(p\). At a pair \(j\notin E\), the
received symbols \(a_j\) and \(a_j+b_j\) determine \(a_j\) and \(b_j\). The
codewords consistent with the output therefore differ from the transmitted
one by \((a,a+b)\) with \(a\in A[E]\) and \(b\in B[E]\), and the conditional
entropy of the codeword given the output is \(\log_2|A[E]|+\log_2|B[E]|\).
Since \(E\) is a \(\BEC(p)\) erasure set for \(A\) and \(B\), its expectation is
\(n(f_A(p)+f_B(p))\).

We turn this channel into the \(\BEC(p)\) by resampling the erasures of the
right symbols: the erasure of the right symbol of each pair is redrawn, so
that this symbol is erased with probability \(p\), independently of its left
symbol and of the other pairs. Once all right
symbols have been resampled, the \(2n\) symbols of \(C\) are erased
independently with probability \(p\) each, as in the \(\BEC(p)\), and the
expected conditional entropy is \(2nf_C(p)\). We resample the pairs one at a
time. The difference \(n(f_A(p)+f_B(p))-2nf_C(p)\) is then the sum of the
expected decreases of the conditional entropy at the \(n\) resampling steps,
and we bound each of these decreases below.

We choose the order of the resampling steps uniformly at random, as follows.
Attach to each pair an independent variable, uniformly distributed in
\([0,p(1-p)]\). For \(z\in[0,p(1-p)]\), we say that the procedure is at stage
\(z\) when the pairs whose variable is at most \(z\), and only those, have been
resampled. As \(z\) increases from \(0\) to \(p(1-p)\), the pairs are thus
resampled one at a time, in increasing order of their variables. At stage
\(z\), each pair has been resampled with probability \(z/(p(1-p))\),
independently of the other pairs. The first two rows of the following table
give the probabilities with which the symbols of a pair are erased before and
after its resampling. The last row gives these probabilities at stage \(z\), as
the average of the first two rows with weights \(1-z/(p(1-p))\) and
\(z/(p(1-p))\). For instance, both symbols are erased with probability
\[
 \Bigl(1-\frac{z}{p(1-p)}\Bigr)p+\frac{z}{p(1-p)}\,p^2=p-z .
\]
\begin{center}
\begin{tabular}{lcccc}
 & both erased & only \(L_j\) erased & only \(R_j\) erased & none erased\\
\hline
before resampling\rule{0pt}{2.6ex} & \(p\) & \(0\) & \(0\) & \(1-p\)\\
after resampling & \(p^2\) & \(p(1-p)\) & \(p(1-p)\) & \((1-p)^2\)\\
at stage \(z\) & \(p-z\) & \(z\) & \(z\) & \(1-p-z\)
\end{tabular}
\end{center}
As \(z\) increases from \(0\) to \(p(1-p)\), the erasures of the two symbols of a
pair thus move from identical to independent, while each symbol remains
erased with probability \(p\). The range \([0,p(1-p)]\) of the variables is chosen
so that, at stage \(z\), each symbol of a pair is the only erased one with
probability \(z\). The random order ensures that, when a pair is resampled at
stage \(z\), the other pairs are independent and erased according to the last
row of the table.

Consider the resampling of pair \(i\), and fix the observation \(y\) outside
this pair. Given \(y\), receiving \(L_i\) alone, \(R_i\) alone, or both reduces
the conditional entropy by \(H(L_i\mid y)\), \(H(R_i\mid y)\), or
\(H(L_i,R_i\mid y)\), respectively. By the first two rows of the table, the
expected reduction is \((1-p)H(L_i,R_i\mid y)\) before the resampling, and
\[
 p(1-p)H(L_i\mid y)+p(1-p)H(R_i\mid y)+(1-p)^2H(L_i,R_i\mid y)
\]
after it. Since \((1-p)-(1-p)^2=p(1-p)\), the resampling decreases the expected
conditional entropy by
\[
 p(1-p)\bigl[H(L_i\mid y)+H(R_i\mid y)-H(L_i,R_i\mid y)\bigr]=p(1-p)\,I(L_i;R_i\mid y)\ge0 .
\]
Let \(E_\cup\) be the set of pairs other than \(i\) with at least one erased
symbol, and \(E_\cap\) the set of those with two. We claim that
\(I(L_i;R_i\mid y)=1\) if \(E_\cup\notin\Omega_{B,i}\) and
\(E_\cap\in\Omega_{A,i}\). If \(E_\cup\notin\Omega_{B,i}\), the sums
\(b_j=L_j+R_j\) observed at the pairs outside \(E_\cup\cup\{i\}\) determine
\(b_i=L_i+R_i\). If \(E_\cap\in\Omega_{A,i}\), there is a word \(w\in A\) with
\(w_i=1\) supported on \(E_\cap\cup\{i\}\). Adding \((w,w)\) to a codeword
preserves the observations outside pair \(i\) and flips both \(L_i\) and
\(R_i\), so \(L_i\) is uniformly distributed given \(y\). Hence
\(R_i=L_i+b_i\) is a copy or complement of the fair bit \(L_i\), and
\(I(L_i;R_i\mid y)=1\). In this case either symbol of the pair reveals the
same bit, so the decrease \(p(1-p)\) is the gain in the probability of receiving at
least one of them.

If pair \(i\) is resampled at stage \(z\), the other pairs are independent and
erased according to the last row of the table, as noted above. Hence every
other pair lies in \(E_\cap\) with probability \(p-z\) and in \(E_\cup\) with
probability \(p+z\), independently of the other pairs.
Since \(E_\cap\subseteq E_\cup\), the pair \((E_\cap,E_\cup)\) has the law of
the pair \((E(p-z),E(p+z))\) of erasure sets obtained from shared variables
\(U_j\). The two conditions above therefore hold with probability
\(\Pr(T_A\le p-z,\ T_B>p+z)\), where \(T_A\) and \(T_B\) are computed at the
coordinate \(i\) from the same variables \(U_j\). Averaging over the variable of pair \(i\), which is uniform in \([0,p(1-p)]\),
and over the pairs, we obtain for a uniformly random coordinate \(i\)
\begin{equation}\label{eq:interpder}
 \begin{aligned}
 f_A(p)+f_B(p)-2f_C(p)&\ge\int_0^{p(1-p)}\Pr(T_A\le p-z,\ T_B>p+z)\,dz\\
 &=\mathbb E\min\{p(1-p),M(p;T_A,T_B)\},
 \end{aligned}
\end{equation}
where the equality holds because the integral is the expected length of the
set of \(z\in[0,p(1-p)]\) with \(z\le p-T_A\) and \(z<T_B-p\), and for each value of
\((T_A,T_B)\) this set is an interval of length
\(\min\{p(1-p),(p-T_A)_+,(T_B-p)_+\}=\min\{p(1-p),M(p;T_A,T_B)\}\).

Since \(B\subseteq A\), every erasure set that prevents decoding the bit at
\(i\) in \(B\) also prevents it in \(A\), so \(T_A\le T_B\). For
\(0\le u\le v\le1\), a direct check on the intervals determined by \(u\),
\((u+v)/2\) and \(v\) gives
\((p-u)_++(p-v)_+-2(p-(u+v)/2)_+=M(p;u,v)\). Applying this with \(u=T_A\) and
\(v=T_B\), and using \(f_D(p)=\mathbb E(p-T_D)_+\) from~\eqref{eq:area} and
\(M-\min\{p(1-p),M\}=(M-p(1-p))_+\), we deduce from \eqref{eq:interpder} that
\[
 2f_C(p)\le 2\,\mathbb E\big(p-(T_A+T_B)/2\big)_+
   +\mathbb E\big(M(p;T_A,T_B)-p(1-p)\big)_+ .
\]
As noted before Lemma~\ref{lem:midpoint},
\(\mathbb ET_C=(\mathbb ET_A+\mathbb ET_B)/2=:c\). For any random
variable \(T\in[0,1]\) with mean \(c\), integrating \(2(p-T)_+\) over
\(p\in[0,1]\) gives \((1-T)^2\), and hence
\[
 2\int_0^1\left\{\mathbb E(p-T)_+-(p-c)_+\right\}dp
 =\mathbb E(1-T)^2-(1-c)^2=\Var T.
\]
Subtracting \(2(p-c)_+\) from both sides of the previous inequality and
integrating over \(p\) gives
\(V_C\le\Var\big((T_A+T_B)/2\big)+\mathbb E J(T_A,T_B)\), and expanding the
variance gives \eqref{eq:mid-var}.
\end{proof}

We record two bounds for later use. For \(0\le u\le v\le1\) and
\(s=(u+v)/2\),
\begin{equation}\label{eq:remainder-bounds}
 J(u,v)=0\quad\text{if } (v-u)/2\le s(1-s),\qquad
 J(u,v)\le \min\!\left\{\frac{(v-u)^2}{4},
                 \frac{v^3}{3}\mathbf1_{\{u<v^2\}}\right\}.
\end{equation}
These follow from the shape of \(M\). Since \(M(p;u,v)=0\) for
\(p\notin[u,v]\), only \(p\in[u,v]\) contributes to \(J\), and there
\[
 M(p;u,v)-p(1-p)=\min\{p^2-u,\ v-2p+p^2\}.
\]
On \([0,1]\) the first term increases and the second decreases, and they are
equal at \(p=s\). Hence \(M(p;u,v)-p(1-p)\le s^2-u=(v-u)/2-s(1-s)\), which
gives the first claim. Next, the integrand of \(J\) is at most \(M\), a
triangle of base \(v-u\) and height \((v-u)/2\), so
\(J(u,v)\le(v-u)^2/4\). Finally, the integrand is positive only if \(u<p^2\)
and \(p\le v\), which requires \(u<v^2\), and it is then at most
\(p^2-u\le p^2\). Integrating \(p^2\) over \([0,v]\) gives \(v^3/3\).

\subsection{Covariance of EXIT functions on separated intervals}\label{sec:windows}
We now develop the tools to bound \(\Cov(T_A,T_B)\) in
Lemma~\ref{lem:midpoint} (specifically, in the one-step variance
bound~\eqref{eq:mid-var}).
At first sight, \(T_A\) and \(T_B\) might seem strongly correlated, since
they are computed at the same coordinate from the same independent
\(\mathrm{Uniform}[0,1]\) variables \(U_j\). What weakens their
correlation is that their means are strictly separated: because
\(B\subsetneq A\), we have \(R_A>R_B\), and hence the area
identity~\eqref{eq:area} 
gives
\[
  \mathbb E T_A = 1 - R_A < 1 - R_B = \mathbb E T_B .
\]
As the erasure probability grows from \(0\) to \(1\), the target bit thus
tends to become unrecoverable in \(A\) strictly earlier than in \(B\). Our
strategy is to choose two erasure probabilities \(p<q\) between the two
means (\(\mathbb E T_A<p<q<\mathbb E T_B\)), clip \(T_A\) to an interval
ending at \(p\) and \(T_B\) to an interval starting at \(q\), and use
Fourier analysis to show that the two clipped thresholds are only weakly
correlated.

First, we simplify the indexing by symmetry. In Lemma~\ref{lem:midpoint},
\(T_A\) and \(T_B\) are evaluated at the same uniformly random coordinate
of \(\mathbb F_2^{m-1}\), the common coordinate set of \(A\) and \(B\).
Translations of \(\mathbb F_2^{m-1}\) preserve both codes simultaneously,
so the joint law of \(T_A\) and \(T_B\) does not depend on the chosen
coordinate, and we take it to be the zero vector
\(0\in\mathbb F_2^{m-1}\). From now on, \(i\) denotes one of the remaining
\(\ell=2^{m-1}-1\) coordinates (a nonzero vector of \(\mathbb F_2^{m-1}\)),
rather than the target coordinate. At any erasure probability
\(p\in[0,1]\), we identify the erasure set \(E(p)=\{i:U_i\le p\}\) with
its indicator vector \((1_{\{U_i\le p\}})_i\in\{0,1\}^\ell\), which we
call the \emph{erasure mask} at \(p\): entry \(i\) equals \(1\) if
coordinate \(i\) is erased at level \(p\) and \(0\) if it is received.
Because the \(U_i\) are independent and uniform on \([0,1]\), the entries
of this mask are independent Bernoulli(\(p\)) bits.

Next, we express the covariance in terms of these masks. For
\(D\in\{A,B\}\) and \(s\in[0,1)\), by
Definition~\ref{def:exit},
the bit at \(0\) cannot be decoded in \(D\) from the nonzero coordinates
outside \(E(s)\) exactly when \(T_D\le s\). Writing each threshold via its
tail integral,
\[
  T_D = \int_0^1 1_{\{T_D>s\}}\,ds
      = \int_0^1 \big(1 - 1_{\{T_D\le s\}}\big)\,ds ,
\]
and expanding the covariance by bilinearity yields
\[
  \Cov(T_A,T_B)
  = \int_0^1\!\!\int_0^1
    \Cov\big(1_{\{T_A\le p\}},1_{\{T_B\le q\}}\big)\,dp\,dq ,
\]
Across two fixed erasure probabilities \(0<p<q<1\), the masks \(E(p)\) and
\(E(q)\) are coupled coordinate by coordinate. On a single coordinate with
\(U\) uniform on \([0,1]\), the event \(\{U\le p\}\) implies
\(\{U\le q\}\), so the indicators \(1_{\{U\le p\}}\) and
\(1_{\{U\le q\}}\) have product \(1_{\{U\le p\}}\) and covariance
\(p-pq=p(1-q)\). Dividing by their standard deviations
\(\sqrt{p(1-p)}\) and \(\sqrt{q(1-q)}\) gives the correlation
\begin{equation}\label{eq:rho}
  \rho
  = \frac{p(1-q)}{\sqrt{p(1-p)\,q(1-q)}}
  = \sqrt{\frac{p(1-q)}{q(1-p)}} < 1 .
\end{equation}
Equivalently, \(\rho^2=\frac{p/(1-p)}{q/(1-q)}\) is the ratio of the
erasure odds at \(p\) to those at \(q\). The two masks disagree precisely
on the coordinates whose variables \(U_i\) fall in \((p,q]\)---received at
level \(p\), yet erased at level \(q\)---so \(\rho\) is small whenever
\(p\) and \(q\) are well separated in odds (in particular, when \(p\ll q\)
or \(1-q\ll 1-p\)).

To carry out the clipping strategy outlined above, for any interval
\(I=[l,u]\subseteq[0,1]\), define the threshold \(T\) \emph{clipped} to
\(I\) by
\begin{equation}\label{eq:clip}
  [T]_I = \min(u,\max(l,T)) = u - \int_l^u 1_{\{T\le s\}}\,ds .
\end{equation}
To verify the second equality, evaluate the integral in three cases: if
\(T\le l\), the indicator equals \(1\) on all of \([l,u]\), giving
\(u-(u-l)=l\); if \(l<T<u\), it equals \(1\) on \([T,u]\), giving
\(u-(u-T)=T\); and if \(T\ge u\), it vanishes on \([l,u)\), giving \(u\).
Conceptually,~\eqref{eq:clip} observes the erasure process only through the
window \(s\in[l,u)\). Inside that window, any coordinate with \(U_i\le l\)
is already erased throughout, so its exact value below \(l\) is unseen; any
coordinate with \(U_i\ge u\) remains received throughout, so its exact
value above \(u\) is unseen; only coordinates with \(U_i\in(l,u)\) reveal
their exact values. Formally, \(1_{\{U_i\le s\}}=1_{\{[U_i]_I\le s\}}\)
for every \(s\in[l,u)\), so the masks \(E(s)\) for \(s\in[l,u)\)---and
hence \([T]_I\) by~\eqref{eq:clip}---are determined by the clipped
variables \(([U_i]_I)_i\). In particular, given \(0<p<q<1\), if
\(I_A\subseteq[0,p]\), then \([T_A]_{I_A}\) is determined by the variables
\(U_i\) clipped to \([0,p]\); similarly, if \(I_B\subseteq[q,1]\), then
\([T_B]_{I_B}\) is determined by the variables \(U_i\) clipped to
\([q,1]\). The next lemma shows that any two such variables interact only
through the masks \(E(p)\) and \(E(q)\)---their covariance equals that of
their conditional expectations given these two masks---and computes it
explicitly in the Fourier bases defined below.

As in Section~\ref{sec:model}, \(\mathbb E_p\) and \(\Var_p\) denote
expectation and variance over a vector \(x\) of \(\ell\) independent
Bernoulli(\(p\)) bits, and for \(q\ge 1\) we write the \(L^q\)-norm of a
function \(f\) of \(x\) as \(\|f\|_q=(\mathbb E_p|f|^q)^{1/q}\).
Standardizing each bit to mean zero and variance one gives the factors
\((x_i-p)/\sqrt{p(1-p)}\), and taking products over subsets \(S\) of the
nonzero coordinates yields the basis functions
\[
  \chi_S^p(x) = \prod_{i\in S}\frac{x_i-p}{\sqrt{p(1-p)}} ,
\]
with \(\chi_\varnothing^p=1\). By independence of the bits, these
\(2^\ell\) functions satisfy
\(\mathbb E_p[\chi_S^p\chi_T^p]=1_{\{S=T\}}\) and therefore form an
orthonormal basis. Every function \(f\) of \(x\) thus admits the unique
expansion
\[
  f(x) = \sum_S \widehat f_p(S)\,\chi_S^p(x) ,
  \qquad \widehat f_p(S) = \mathbb E_p[f\chi_S^p] ,
\]
where \(\widehat f_p(S)\) are the \emph{Fourier coefficients} of \(f\) at
bias \(p\). The degree-\(0\) term is the mean
\(\widehat f_p(\varnothing)=\mathbb E_p f\), degree-\(1\) terms capture
individual coordinate effects, and higher degrees \(|S|\) measure joint
interactions among \(|S|\) coordinates simultaneously; by Parseval's
identity, \(\Var_p f = \sum_{S\ne\varnothing}\widehat f_p(S)^2\). Let
\(P_{a:b}\) and \(P_{\ge k}\) denote the orthogonal projections onto the
span of the \(\chi_S^p\) with \(a\le|S|\le b\) and with \(|S|\ge k\),
respectively, where \(p\) is the erasure probability of the mask on which
the function depends. As
Lemma~\ref{lem:windows}
shows next, expanding in these bases diagonalizes the coupling between
\(E(p)\) and \(E(q)\): distinct subsets are uncorrelated, and matching
subsets of size \(|S|\) are attenuated by the factor \(\rho^{|S|}\)
from~\eqref{eq:rho}. High-degree terms therefore decay geometrically,
leaving only the low-degree terms to be bounded in
Lemmas~\ref{lem:endpoint-drops}--\ref{lem:overlap-fourth}.

\begin{lemma}[Covariance across two erasure probabilities]\label{lem:windows}
Let \(0<p<q<1\) and let \(F,G\) be square-integrable. Suppose \(F\) is determined by the variables \(U_i\) clipped to
\([0,p]\) and \(G\) by the variables \(U_i\) clipped to \([q,1]\). Write
\(f=\mathbb E[F\mid E(p)]\), \(g=\mathbb E[G\mid E(q)]\). Then
\begin{equation}\label{eq:window}
 \Cov(F,G)=\sum_{S\ne\varnothing}\rho^{|S|}\widehat f_p(S)\widehat g_q(S),
\end{equation}
where \(\rho\) is given by \eqref{eq:rho}.
\end{lemma}
\begin{proof}
The variable \(U_i\) clipped to \([0,p]\) is \(\min(U_i,p)\), and clipped to
\([q,1]\) it is \(\max(U_i,q)\). Condition on the masks at \(p\) and \(q\).
At coordinates with \(U_i\le p\), the variable \(\min(U_i,p)=U_i\) is still
random, while \(\max(U_i,q)=q\) is fixed. At coordinates with \(U_i>q\), the
variable \(\max(U_i,q)=U_i\) is still random, while \(\min(U_i,p)=p\) is
fixed. At the remaining coordinates both are fixed. Since the \(U_i\) are
independent, \(F\) and \(G\) are conditionally independent given the two
masks, and their conditional expectations are \(f\) and \(g\), respectively.
Hence \(\Cov(F,G)=\Cov(f,g)\).
It remains to compute \(\Cov(f,g)\). Write \(x\) and \(y\) for the masks at
\(p\) and \(q\), and expand \(f(x)=\sum_S\widehat f_p(S)\chi_S^p(x)\) and
\(g(y)=\sum_T\widehat g_q(T)\chi_T^q(y)\). For each coordinate \(i\), the
factors \((x_i-p)/\sqrt{p(1-p)}\) and \((y_i-q)/\sqrt{q(1-q)}\) are the standardized
indicators of \(U_i\le p\) and \(U_i\le q\), so they have mean zero and
correlation \(\rho\) by \eqref{eq:rho}. Since the pairs \((x_i,y_i)\) are independent across
coordinates, \(\mathbb E[\chi_S^p(x)\chi_T^q(y)]\) factorizes over
coordinates. It vanishes if \(S\ne T\), because a coordinate in only one of
the two sets contributes a factor of mean zero, and it equals \(\rho^{|S|}\)
if \(S=T\). The term with \(S=T=\varnothing\) is the product of the means, so
it cancels in the covariance, which proves \eqref{eq:window}.
\end{proof}

High degrees in \eqref{eq:window} already have the small factor \(\rho^k\).
To control the low degrees, we first bound degree one by asking which
coordinate, when erased, prevents decoding the bit at \(0\). We state this
bound for a general threshold. Let \(\Omega\) be an increasing family of
subsets of a finite set \(J\) of coordinates, that is, \(E\in\Omega\) and
\(E\subseteq E'\subseteq J\) imply \(E'\in\Omega\). With
\(E(p)=\{j\in J:U_j\le p\}\), the threshold of \(\Omega\) is
\[
 T=\min\{p\in[0,1]:E(p)\in\Omega\},
\]
with \(T=1\) if no such \(p\) exists. We call \(\Omega\) transitive if it is
invariant under a group of permutations of \(J\) that acts transitively on
\(J\). By Definition~\ref{def:exit}, for \(D\in\{A,B\}\), the extrinsic
threshold \(T_D\) of the bit at \(0\) is the threshold of \(\Omega_{D,0}\), a
family of sets of nonzero vectors of \(\mathbb F_2^{m-1}\). The invertible
linear maps of \(\mathbb F_2^{m-1}\) preserve \(A\) and \(B\), fix \(0\), and act
transitively on the nonzero vectors. Hence \(\Omega_{D,0}\) is transitive.

\begin{lemma}[Degree-one coefficients of a clipped threshold]\label{lem:endpoint-drops}
Let \(T\) be the threshold of a transitive increasing family of subsets of a
set of \(\ell\) coordinates, and let \(p\in(0,1)\) be an endpoint of an interval
\(I\subseteq[0,1]\). Then the function
\(f_{I,p}=\mathbb E\bigl([T]_I\mid E(p)\bigr)\) is decreasing in the mask,
that is, it does not increase when bits of the mask are switched from zero to
one, and
\begin{equation}\label{eq:endpoint-level-one}
 \sum_{|S|=1}\widehat f_{I,p}(S)^2\le p(1-p)/\ell .
\end{equation}
\end{lemma}
\begin{proof}
For each coordinate \(i\), let \(B_i=f_{I,p}|_{x_i=0}-f_{I,p}|_{x_i=1}\) be
the change of \(f_{I,p}\) when bit \(i\) of the mask is switched from zero to
one; it is a function of the other bits of the mask. We show below that
\(B_i\ge0\) and \(\mathbb E_pB_i\le1/\ell\) for every \(i\). The first
property is the claimed monotonicity of \(f_{I,p}\). The second gives
\eqref{eq:endpoint-level-one}, since
\(\widehat f_{I,p}(\{i\})=-\sqrt{p(1-p)}\,\mathbb E_pB_i\) and therefore
\[
 \sum_{|S|=1}\widehat f_{I,p}(S)^2=p(1-p)\sum_i(\mathbb E_pB_i)^2
 \le p(1-p)\,\ell\cdot\ell^{-2}=p(1-p)/\ell .
\]

Fix \(i\) and the variables \(U_j\), \(j\ne i\), and let \(a_i\le b_i\) be the
values of \(T\) when coordinate \(i\) is erased from the start and when it is
never erased, respectively. Then \(T=[U_i]_{[a_i,b_i]}\), so \([T]_I\) is a
nondecreasing function of \(U_i\) whose values lie in an interval of length at
most \(b_i-a_i\). Given the mask, \(U_i\) is uniform on \([0,p]\) if
\(x_i=1\) and on \((p,1]\) if \(x_i=0\), independently of the other
variables. Switching \(x_i\) from zero to one therefore does not increase
\([T]_I\), and decreases it by at most \(b_i-a_i\). Taking conditional
expectations gives \(B_i\ge0\) and \(\mathbb E_pB_i\le\mathbb E[b_i-a_i]\).

Finally, \(\mathbb E[b_i-a_i]=\Pr(a_i<U_i<b_i)\) is the probability that the
erasure set enters the family exactly when coordinate \(i\) is erased. If \(T\)
is not constant, this happens for exactly one coordinate, and, by
transitivity, it happens for each coordinate with probability \(1/\ell\). If
\(T\) is constant, then \(B_i=0\). Hence \(\mathbb E_pB_i\le1/\ell\).
\end{proof}

Lemma~\ref{lem:endpoint-drops} 
bounds only the degree-\(1\) Fourier weight of \(f_{I,p}\). For any
integer \(j\ge 0\), the next lemma lifts a degree-\(1\) bound to all low
degrees \(1\le|S|\le j+1\), for a general monotone function \(f\) of the
mask (later applied both to conditional expectations of clipped thresholds
and to the indicator \(1_{\{T_D\le p\}}\)). The link is the discrete
derivative \(B_i(x)=|f(x^{i\to 1})-f(x^{i\to 0})|\): removing coordinate
\(i\) shifts the Fourier terms of \(f\) of degree at most \(j+1\) down to
degree at most \(j\) in \(B_i\), and monotonicity ensures that the
difference \(f(x^{i\to 1})-f(x^{i\to 0})\) keeps the same sign, so that
\(\|B_i\|_1=\mathbb E_p B_i=|\widehat f_p(\{i\})|/\sqrt{p(1-p)}\). If a
fourth-moment (hypercontractive-type) inequality \(\|Q\|_4\le A_j\|Q\|_2\)
holds for every polynomial \(Q\) of degree at most \(j\), it keeps \(Q\)
from being overly spiky and thereby limits how strongly a nonnegative
function can correlate with low-degree polynomials when its \(L^1\)-norm
is small relative to its \(L^2\)-norm. Crucially, the lemma requires this
bound only for polynomials \(Q\) sharing the symmetries of \(B_i\): when
\(r/m\) is bounded away from \(1/2\) (Section~\ref{sec:deviation}), 
the erasure probability \(p\) decays polynomially in \(n\), and invariance
yields a far smaller constant \(A_j\) than for arbitrary degree-\(j\)
polynomials. The result is stated below and the proof is deferred to Appendix~\ref{app:windows}.

\begin{lemma}[Low degrees from fourth moments]\label{lem:fourth-moment-projection}
Let \(f\) be a monotone function of a vector \(x\) of \(\ell\) independent
Bernoulli(\(p\)) bits. For each \(i\), write
\(B_i(x)=|f(x^{i\to1})-f(x^{i\to0})|\), where \(x^{i\to a}\) sets bit \(i\) to \(a\).
Suppose \(\|Q\|_4\le A_j\|Q\|_2\) for all polynomials of degree at most
\(j\) on the other coordinates invariant under the coordinate permutations
fixing \(i\) and preserving \(B_i\). Then
\begin{equation}\label{eq:pivot-dual}
 \|P_{1:j+1} f\|_2^2\le A_j^2\Bigl(\Var_p f\sum_{|S|=1}\widehat f_p(S)^2\Bigr)^{1/2}.
\end{equation}
\end{lemma}

The next lemma bounds the constant \(A_j\) in
Lemma~\ref{lem:fourth-moment-projection}. We use it both for orders close to
\(m/2\) (Section~\ref{sec:central}) and for orders above \(m/2\)
(Section~\ref{sec:deviation}).

\begin{lemma}[Fourth moment and overlap of Fourier supports]\label{lem:overlap-fourth}
For a nonzero polynomial \(Q\) of degree at most \(j\) at bias \(p\),
sample \(S,S'\) independently with
\(\Pr(S=U)=\widehat Q_p(U)^2/\|Q\|_2^2\). Then
\begin{equation}\label{eq:overlap-fourth}
 \frac{\|Q\|_4^4}{\|Q\|_2^4}\le 6^{2j}\,\mathbb E\,(p(1-p))^{-|S\cap S'|}.
\end{equation}
\end{lemma}
\new{The proof is given in Appendix~\ref{app:windows}. The idea is to
symmetrize: replacing each standardized bit by the difference of two
independent copies can only increase the fourth moment of \(Q\), and, given
their magnitudes, the differences have independent fair signs. For a polynomial
\(\sum_Sb_S\prod_{i\in S}\varepsilon_i\) in independent fair signs
\(\varepsilon_i\) with real coefficients \(b_S\), an induction on the
coordinates shows that its squared \(L^4\) norm is at most
\(\sum_S3^{|S|}b_S^2\).
We apply this bound for fixed magnitudes of the differences, with \(b_S\)
equal to \(\widehat Q_p(S)\) times the product of the magnitudes over \(S\).
Squaring it gives a sum over pairs \((S,S')\) of Fourier supports, in which the
magnitude at a coordinate of \(S\cap S'\) appears to the fourth power and at any
other coordinate of \(S\cup S'\) to the second power. A difference vanishes
unless the two copies disagree, which happens with probability \(2p(1-p)\), and
then has magnitude \((p(1-p))^{-1/2}\), so its second and fourth moments are
\(2\) and \(2/(p(1-p))\). Averaging over the magnitudes therefore costs an extra
factor \(1/(p(1-p))\) for each coordinate shared by \(S\) and \(S'\), and, after
dividing by \(\|Q\|_2^4\), the sum over pairs becomes the expectation
in~\eqref{eq:overlap-fourth}.}

\subsection{Orders close to \texorpdfstring{\(m/2\)}{m/2}}\label{sec:central}
Let \(C=\RM(m,r)\), \(A=\RM(m-1,r)\) and \(B=\RM(m-1,r-1)\), and let
\(n=2^{m-1}\) be the length of \(A\) and \(B\). Write \(c_D=\mathbb E T_D=1-R_D\), \(c=c_C\) and
\(d=\min(c,1-c)\). Then, we have
\[
 t=2^{-m}\binom{m-1}{r},\qquad c_A=c-t,\qquad c_B=c+t .
\]
Our goal is to show that the covariance \(\Cov(T_A,T_B)\) contributes only a
lower-order term to \eqref{eq:mid-var}. To do so, we restrict the two thresholds to
disjoint intervals around their means. The separation \(2t\) between those
means determines the size of the gap between the intervals. The next lemma
estimates this separation.

\begin{lemma}[Spacing of the means]\label{lem:central-spacing}
If \(r/m\to1/2\), then \(t=o(d)\) and
\begin{equation}\label{eq:central-scale}
 \frac{t}{d}\,\frac{\log n}{\log(2/d)}\longrightarrow\infty.
\end{equation}
If \(r/m\to\alpha\in(0,1)\setminus\{1/2\}\), then
\(t/d\to|2\alpha-1|\) and \(d=n^{-[1-h_2(\alpha)]+o(1)}\), where \(h_2\) is the binary entropy function,
\(h_2(\alpha)=-\alpha\log_2\alpha-(1-\alpha)\log_2(1-\alpha)\).
\end{lemma}
The proof is given in Appendix~\ref{app:central}. The idea is that \(t\) is a normalized
binomial coefficient and \(d\) a binomial tail, so their ratio can be estimated
through Mills' ratio~\cite{mckay}.

For \(D\in\{A,B\}\), we clip \(T_D\) to the interval
\(I_D=[c_D-L,c_D+L]\) of radius \(L=t/2\) around its mean. Since
\(c_B-c_A=2t\), the two intervals are separated by a gap of length \(t\). The difference
\(T_D-[T_D]_{I_D}\) between the threshold and its clipped version is the
clipping error, and the next lemma shows that its mean square is
\(o(V_D)\).

\begin{lemma}[Clipping for orders close to \(m/2\)]\label{lem:central-clip}
Suppose \(r/m\to1/2\). Then, eventually, \(I_A\) and \(I_B\) lie in
\((0,1)\), and, for \(D\in\{A,B\}\),
\[
 \mathbb E(T_D-[T_D]_{I_D})^2=o(V_D).
\]
\end{lemma}
The proof is given in Appendix~\ref{app:central}. The idea is to use the
sharp-threshold inequality of~\cite{rossignol} for transitive increasing
families: the EXIT function \(h_D\), which is the distribution function of
\(T_D\), rises from near zero to near one within a window much narrower than
\(I_D\), so that the clipping error is negligible.

\begin{lemma}[Variance recurrence for orders close to \(m/2\)]\label{lem:central}
Along every sequence with \(m\to\infty\) and \(r/m\to1/2\),
\[
 V_C\le(\tfrac14+o(1))(V_A+V_B)+n^{-1+o(1)} .
\]
\end{lemma}
\begin{proof}
By Lemma~\ref{lem:midpoint},
\[
 V_C\le\tfrac14(V_A+V_B)+\tfrac12\Cov(T_A,T_B)+\mathbb EJ(T_A,T_B).
\]
Since \(\sqrt{V_AV_B}\le(V_A+V_B)/2\), it therefore suffices to show that
\begin{equation}\label{eq:central-two-bounds}
 |\Cov(T_A,T_B)|\le n^{-1+o(1)}+o\bigl(\sqrt{V_AV_B}\bigr),\qquad
 \mathbb EJ(T_A,T_B)=o(V_A+V_B).
\end{equation}
We first bound the covariance of the clipped thresholds \(X_D=[T_D]_{I_D}\),
\(D\in\{A,B\}\), then return to the original thresholds, and finally bound
\(\mathbb EJ(T_A,T_B)\).

The interval \(I_A=[c-3t/2,c-t/2]\) ends at \(p=c-t/2\), and the interval
\(I_B=[c+t/2,c+3t/2]\) starts at \(q=c+t/2\), so that \(q-p=t\). By
Lemma~\ref{lem:central-clip}, \(0<p<q<1\) for large \(m\). By
\eqref{eq:clip}, \(X_A\) is determined by the variables \(U_j\) clipped to
\(I_A\), and hence by the variables \(U_j\) clipped to \([0,p]\). Similarly,
\(X_B\) is determined by the variables \(U_j\) clipped to \([q,1]\). Put
\[
 g_A=\mathbb E[X_A\mid E(p)],\qquad g_B=\mathbb E[X_B\mid E(q)],
\]
and write \(\widehat g_A(S)\) and \(\widehat g_B(S)\) for the Fourier
coefficients of \(g_A\) at bias \(p\) and of \(g_B\) at bias \(q\).
Lemma~\ref{lem:windows} gives
\begin{equation}\label{eq:central-cov}
 \Cov(X_A,X_B)=\sum_{S\ne\varnothing}\rho^{|S|}\,\widehat g_A(S)\,\widehat g_B(S),
\end{equation}
where \(\rho<1\) is given by \eqref{eq:rho}.

We next estimate \(\rho\). By Lemma~\ref{lem:central-spacing}, \(t=o(d)\).
For \(p\le s\le q\), we have \(|s-c|\le t/2=o(d)\), and \(d=\min(c,1-c)\).
Hence \(s=(1+o(1))c\) and \(1-s=(1+o(1))(1-c)\). As
\(d/2\le c(1-c)\le d\), it follows that \(s(1-s)\asymp d\) for \(p\le s\le q\).
By \eqref{eq:rho},
\[
 -\log\rho=\frac12\log\frac{q(1-p)}{p(1-q)}
 =\frac12\int_p^q\Bigl(\frac1s+\frac1{1-s}\Bigr)ds
 =\frac12\int_p^q\frac{ds}{s(1-s)}\asymp\frac td,
\]
since the integrand is of order \(1/d\) on an interval of length \(t\). In
particular, \(\rho\to1\), and the factor \(\rho^{|S|}\) in
\eqref{eq:central-cov} is small only for \(|S|\) much larger than \(d/t\).

By \eqref{eq:central-scale}, \(d/t=o(\log n/\log(2/d))\). We can therefore
choose an integer \(k\ge2\) with
\[
 \frac{d}{t}=o(k),\qquad k=o\!\left(\frac{\log n}{\log(2/d)}\right).
\]
We split the sum in \eqref{eq:central-cov} at the degree \(k\). The terms with
\(|S|\ge k\) carry a factor \(\rho^{|S|}\le\rho^k\), and
\(\rho^k=e^{-k\log(1/\rho)}=o(1)\), since \(\log(1/\rho)\asymp t/d\) and
\(d/t=o(k)\). We bound the terms with \(|S|<k\) using
Lemmas~\ref{lem:endpoint-drops}--\ref{lem:overlap-fourth}, and the condition
\(k=o(\log n/\log(2/d))\) makes the resulting bound subpolynomial in \(n\).

Put \(j=k-2\), and let \(s\in\{p,q\}\). For a polynomial \(Q\) of degree at
most \(j\) at bias \(s\), the sets \(S\) and \(S'\) in
Lemma~\ref{lem:overlap-fourth} satisfy \(|S\cap S'|\le j\). As \(s(1-s)\le1\),
\eqref{eq:overlap-fourth} gives \(\|Q\|_4\le A_j\|Q\|_2\) with
\[
 A_j^4=6^{2j}\bigl(s(1-s)\bigr)^{-j}=\exp\bigl(O(k\log(2/d))\bigr)=n^{o(1)},
\]
where we used \(s(1-s)\asymp d\) and the choice of \(k\). Thus the hypothesis
of Lemma~\ref{lem:fourth-moment-projection} holds with this \(A_j\).

We next note that, for \(D\in\{A,B\}\),
\[
 \Var(g_D)\le\Var(X_D)\le V_D .
\]
The first inequality holds because conditioning reduces variance. For the
second, let \(T_D'\) be an independent copy of \(T_D\). Since clipping is
1-Lipschitz,
\[
 2\Var(X_D)=\mathbb E\bigl([T_D]_{I_D}-[T_D']_{I_D}\bigr)^2
 \le\mathbb E(T_D-T_D')^2=2V_D .
\]

We now bound the low-degree parts of \(g_A\) and \(g_B\). As noted before
Lemma~\ref{lem:endpoint-drops}, \(T_D\) is the threshold of the transitive
increasing family \(\Omega_{D,0}\) of sets of nonzero coordinates. Since \(p\)
is an endpoint of \(I_A\) and \(q\) is an endpoint of \(I_B\),
Lemma~\ref{lem:endpoint-drops} shows that \(g_D\) is monotone and that
\[
 \sum_{|S|=1}\widehat g_D(S)^2\le\frac{s(1-s)}{n-1},
\]
where \(s=p\) for \(D=A\) and \(s=q\) for \(D=B\).
Lemma~\ref{lem:fourth-moment-projection} with \(j=k-2\) therefore gives
\[
 \|P_{1:k-1}g_D\|_2^2
 \le A_j^2\Bigl(\Var(g_D)\,\frac{s(1-s)}{n-1}\Bigr)^{1/2}
 \le n^{-1/2+o(1)}\sqrt{V_D},
\]
where the last step uses \(A_j^2=n^{o(1)}\), \(s(1-s)\le1\) and
\(\Var(g_D)\le V_D\).

Next we bound \eqref{eq:central-cov}. Put \(\sigma=\sqrt{V_AV_B}\). For
the terms with \(1\le|S|\le k-1\), we use \(\rho\le1\) and the Cauchy--Schwarz
inequality:
\[
 \Bigl|\sum_{1\le|S|\le k-1}\rho^{|S|}\,\widehat g_A(S)\,\widehat g_B(S)\Bigr|
 \le\|P_{1:k-1}g_A\|_2\,\|P_{1:k-1}g_B\|_2
 \le n^{-1/2+o(1)}\sqrt\sigma .
\]
For the terms with \(|S|\ge k\), we use \(\rho^{|S|}\le\rho^k\), the
Cauchy--Schwarz inequality and Parseval's identity:
\[
 \Bigl|\sum_{|S|\ge k}\rho^{|S|}\,\widehat g_A(S)\,\widehat g_B(S)\Bigr|
 \le\rho^k\sqrt{\Var(g_A)\Var(g_B)}\le\rho^k\sigma=o(\sigma).
\]
Finally, Young's inequality \(2xy\le x^2\log n+y^2/\log n\), with
\(x=n^{-1/2+o(1)}\) and \(y=\sqrt\sigma\), gives
\(n^{-1/2+o(1)}\sqrt\sigma\le n^{-1+o(1)}+\sigma/\log n\). Hence
\[
 |\Cov(X_A,X_B)|\le n^{-1+o(1)}+o(\sigma).
\]

We now return to the original thresholds. Let \(\Delta_D=T_D-X_D\) be the
clipping error, so that \(\mathbb E\Delta_D^2=o(V_D)\) by
Lemma~\ref{lem:central-clip}. Then, we have
\[
 \Cov(T_A,T_B)-\Cov(X_A,X_B)=\Cov(\Delta_A,T_B)+\Cov(X_A,\Delta_B).
\]
By the Cauchy--Schwarz inequality and \(\Var(X_A)\le V_A\), the right side
is at most
\[
 \sqrt{\mathbb E\Delta_A^2\,V_B}+\sqrt{V_A\,\mathbb E\Delta_B^2}=o(\sigma)
\]
in absolute value. Together with the bound on \(\Cov(X_A,X_B)\), this proves
the first bound in \eqref{eq:central-two-bounds}.

It remains to bound \(\mathbb EJ(T_A,T_B)\). For this, we apply
\eqref{eq:remainder-bounds} with \(u=T_A\) and \(v=T_B\), recalling that
\(T_A\le T_B\). Let \(\delta=\max(|\Delta_A|,|\Delta_B|)\). Since \(X_A\in I_A\)
and \(X_B\in I_B\) lie within \(3t/2\) of \(c\), both \(T_A\) and \(T_B\) lie
within \(3t/2+\delta\) of \(c\).

If \(\delta\le3t/2\), then \(T_B-T_A\le6t\), and the midpoint
\(w=(T_A+T_B)/2\) satisfies \(|w-c|\le3t\). Since \(x\mapsto x(1-x)\) is
1-Lipschitz on \([0,1]\) and \(t=o(d)\), we have, for large \(m\),
\[
 w(1-w)\ge c(1-c)-3t\ge\frac d2-3t\ge3t\ge\frac{T_B-T_A}2 .
\]
Hence \(J(T_A,T_B)=0\) by \eqref{eq:remainder-bounds}.

If \(\delta>3t/2\), then \(3t<2\delta\), and
\[
 T_B-T_A\le|T_B-X_B|+(X_B-X_A)+|X_A-T_A|\le3t+2\delta<4\delta .
\]
Hence \(J(T_A,T_B)\le(T_B-T_A)^2/4<4\delta^2\) by \eqref{eq:remainder-bounds}.

In both cases, \(J(T_A,T_B)\le4\delta^2\le4(\Delta_A^2+\Delta_B^2)\) for
large \(m\). Taking expectations and using Lemma~\ref{lem:central-clip} gives
\[
 \mathbb EJ(T_A,T_B)\le4\bigl(\mathbb E\Delta_A^2+\mathbb E\Delta_B^2\bigr)
 =o(V_A+V_B),
\]
which is the second bound in \eqref{eq:central-two-bounds}.
\end{proof}

\subsection{Orders above \texorpdfstring{\(m/2\)}{m/2}}\label{sec:deviation}

Suppose \(r/m\to\alpha\in(1/2,1)\). Then \(c=1-R_C<1/2\) for large \(m\),
so that \(d=c\). Since \(c_A=d-t\) and \(c_B=d+t\),
Lemma~\ref{lem:central-spacing} gives
\begin{equation}\label{eq:sparse-spacing}
 d=n^{-\beta+o(1)},\qquad \beta=1-h_2(\alpha),\qquad
 \frac{c_A}{d}\to2(1-\alpha),\quad \frac{c_B}{d}\to2\alpha,\quad
 \frac{c_A}{c_B}\to s:=\frac{1-\alpha}{\alpha}.
\end{equation}
Thus \(d\), \(c_A\) and \(c_B\) tend to zero at the same rate, while the ratio
\(c_A/c_B\) tends to \(s<1\). Here \(n=2^{m-1}\), and throughout we use the
joint law of \(T_A\) and \(T_B\) under shared variables \(U_j\).

\subsubsection{Concentration relative to the mean}\label{subsec:relative}

\begin{lemma}[Tails of the threshold of an increasing family]\label{lem:threshold-moment}
Let \(T\) be the threshold of an increasing family \(\Omega\) of subsets of a
finite set \(J\) of coordinates, and put \(c=\mathbb ET\) and
\(S(u)=\Pr(T>u)\). Then \(S(u+v)\le S(u)S(v)\)
for \(u,v\ge0\), \(\mathbb ET^k\le k!c^k\) for integers \(k\ge1\), and
\(\Var T\le c^2\). If \(0<p_0\le p<1\), then
\begin{equation}\label{eq:survival-power}
 S(p)\le S(p_0)^{p/p_0}.
\end{equation}
\end{lemma}
The proof is given in Appendix~\ref{app:deviation}. The key point is the
inequality  \(S(u+v)\le S(u)S(v)\): the union of two independent erasure sets, with erasure
probabilities \(u\) and \(v\), has erasure probability at most \(u+v\), and
it belongs to \(\Omega\) as soon as one of the two sets does.

For an RM code \(D\), translations preserve \(D\) and act transitively on its
coordinates, so \(T_D\) has the same law as the threshold of
\(\Omega_{D,0}\), as noted at the beginning of Section~\ref{sec:windows} for
\(A\) and \(B\). Hence Lemma~\ref{lem:threshold-moment} applies to \(T_D\) for
\(D\in\{A,B,C\}\).

\begin{lemma}[Relative concentration]\label{lem:relative-sparse}
For every sequence with \(r/m\to\alpha\in(1/2,1)\), we have
\(V_D/c_D^2\to0\) for each \(D\in\{A,B,C\}\).
\end{lemma}
The proof is given in Appendix~\ref{app:deviation}. The argument is by
contradiction: if \(V_D/c_D^2\) did not tend to zero, \eqref{eq:mid-var}
would force \(T_A/c_A\) and \(T_B/c_B\) to be asymptotically perfectly
correlated, which Lemma~\ref{lem:windows} excludes.

In the proof of Lemma~\ref{lem:deviation} below, we replace \(T_A\) by
\(\min(T_A,(1+\eta)c_A)\) for a small fixed \(\eta>0\). The next lemma shows
that the mean square of the resulting change is \(o(V_A)\), and that the error
term \(\mathbb EJ(T_A,T_B)\) in \eqref{eq:mid-var} is negligible.

\begin{lemma}[Negligible upper tails and error term]\label{lem:sparse-upper}
For \(D\in\{A,B\}\) and every fixed \(\eta>0\),
\[
 \mathbb E\bigl[T_D^2\mathbf 1_{\{T_D>(1+\eta)c_D\}}\bigr]=o(V_D).
\]
Moreover, \(\mathbb EJ(T_A,T_B)=o(V_A+V_B)\).
\end{lemma}
The proof is given in Appendix~\ref{app:deviation}. The first claim is
obtained by sharpening Chebyshev's inequality through
\eqref{eq:survival-power}, and the second follows from it and the bounds
\eqref{eq:remainder-bounds} on \(J\).

\subsubsection{Fourier supports at small erasure probabilities}\label{subsec:supports}

To bound \(\Cov(T_A,T_B)\), we again use
Lemmas~\ref{lem:endpoint-drops}--\ref{lem:overlap-fourth} for the low Fourier
degrees. In Section~\ref{sec:central}, we bounded the right side of
\eqref{eq:overlap-fourth} using only \(|S\cap S'|\le j\), and the choice of
\(k\) made the resulting bound \(n^{o(1)}\). Here the relevant erasure
probabilities \(p\) satisfy \(p(1-p)=n^{-\beta+o(1)}\), and the same argument
would lose a factor \(n^{j\beta+o(1)}\). Instead, we show that large overlaps
\(S\cap S'\) are unlikely. For this, we use that the invertible linear maps of
\(\mathbb F_2^{m-1}\) preserve \(A\) and \(B\), fix \(0\), and act transitively
on the other \(\ell=n-1\) coordinates, which are the nonzero vectors of
\(\mathbb F_2^{m-1}\). For \(t\ge1\) and \(j\ge0\), put
\[
 r_t=\begin{cases}1,&1\le t\le2,\\2,&3\le t\le6,\\3,&t\ge7,\end{cases}
 \qquad L_j(\beta)=\max\big(\{0\}\cup\{t\beta-r_t:1\le t\le j\}\big).
\]
In particular, \(L_0(\beta)=0\). In the proof of the next lemma, we show that
an overlap of \(t\) coordinates has probability \(O(n^{-r_t})\), while it
contributes the factor \((p(1-p))^{-t}=n^{t\beta+o(1)}\) to
\eqref{eq:overlap-fourth}. Thus \(L_j(\beta)\) is the largest exponent of
\(n\) arising from overlaps of at most \(j\) coordinates.

\begin{lemma}[Low degrees of a clipped threshold and slope of the EXIT function]\label{lem:sparse-projection}
Let \(D\in\{A,B\}\), fix an integer \(j\ge0\), and put
\(\lambda=1+\beta-L_j(\beta)\). Let \(p\in(0,1)\) satisfy
\(p(1-p)=n^{-\beta+o(1)}\). If \(p\) is an endpoint of an interval
\(I\subseteq[0,1]\), then \(f=\mathbb E([T_D]_I\mid E(p))\) satisfies
\begin{equation}\label{eq:sparse-threshold-proj}
 \|P_{1:j+1}f\|_2^2\le n^{-\lambda/2+o(1)}\sqrt{\Var f}.
\end{equation}
If \(L_j(\beta)<1-\beta\), then
\begin{equation}\label{eq:sparse-slope}
 p(1-p)\,h_D'(p)\ge(j+2-o(1))\,h_D(p)\bigl(1-h_D(p)\bigr).
\end{equation}
The \(o(1)\) terms depend on \(p\) only through the \(o(1)\) term in
\(p(1-p)=n^{-\beta+o(1)}\).
\end{lemma}
\new{The proof is given in Appendix~\ref{app:deviation}. The idea is that the
invariance under invertible linear maps makes large overlaps \(S\cap S'\)
unlikely, as explained above, so that Lemma~\ref{lem:overlap-fourth} gives a
good constant \(A_j\) in Lemma~\ref{lem:fourth-moment-projection}. Applied to
\(f\), Lemma~\ref{lem:fourth-moment-projection} then
gives~\eqref{eq:sparse-threshold-proj}. Applied to the indicator that the bit
at \(0\) cannot be decoded, it shows that the Fourier weight of this indicator
on degrees at most \(j+1\) is negligible compared with \(p(1-p)h_D'(p)\), which,
by the Margulis--Russo formula~\cite{margulis,russo}, is its total Fourier
weight with each degree counted by its size; this gives~\eqref{eq:sparse-slope}.}

\subsubsection{The covariance of the two thresholds}\label{subsec:children-cov}

We now bound \(\Cov(T_A,T_B)\). By Lemma~\ref{lem:sparse-upper}, we may
replace \(T_A\) by \(\min(T_A,p)\) with \(p=(1+\eta)c_A\), which is determined
by the variables \(U_j\) clipped to \([0,p]\). \new{Let
\(f=\mathbb E[\min(T_A,p)\mid E(p)]\), viewed as a function of the erasure mask
at \(p\). By~\eqref{eq:sparse-threshold-proj}, the Fourier components of \(f\)
of degrees \(1\) to \(K-1\), for a fixed \(K\) chosen below, have squared norm
at most a negative power of \(n\) times \(\sqrt{V_A}\), so that their
contribution to \(\Cov(T_A,T_B)\) is at most a small multiple of \(V_A+V_B\) plus
a term that decays polynomially in \(n\).} For the
components of degree at least \(K\), Lemma~\ref{lem:windows} shows that the
covariance with a function of the variables \(U_j\) clipped to \([q,1]\),
\(q>p\), carries a factor at most \((p/q)^{K/2}\). We write \(T_B\) in terms of
the events \(\{T_B\le q\}\). For \(q\) close to \(c_B\), the factor
\((p/q)^{K/2}\) is small, since \(c_A/c_B\to s<1\). For smaller \(q\), this
factor is close to one, but the event \(\{T_B\le q\}\) is unlikely by
\eqref{eq:sparse-slope}.

\begin{lemma}[Variance recurrence for orders above \(m/2\)]\label{lem:deviation}
With \(\beta,s\) from \eqref{eq:sparse-spacing}, fix an integer \(K\ge2\)
with \(L_{K-2}(\beta)<1-\beta\), and put \(\lambda=1+\beta-L_{K-2}(\beta)\).
For every \(s<z<1\) and \(\delta>0\), eventually
\begin{equation}\label{eq:deviation-rec}
 V_C\le (1/4+\delta)(V_A+V_B)
       +\frac{(s/z)^{K/2}}{2(1-z)}\sqrt{V_AV_B}
       +n^{-\lambda+\delta}.
\end{equation}
\end{lemma}

\begin{proof}
We first show that, for every \(s<z<1\) and \(\delta>0\), eventually
\begin{equation}\label{eq:cov}
 \Cov(T_A,T_B)\le \frac{(s/z)^{K/2}}{1-z}\sqrt{V_AV_B}
       +\delta(V_A+V_B)+n^{-\lambda+\delta}.
\end{equation}
Fix \(s<z<1\) and \(\delta>0\), and choose \(\eta>0\) so small that
\((1+\eta)s<z\) and
\[
 \frac{((1+\eta)s/z)^{K/2}}{1-z}\le\frac{(s/z)^{K/2}}{1-z}+\frac\delta2 .
\]
Put \(p=(1+\eta)c_A\) and \(b=zc_B\). Since \(c_A/c_B\to s\) by
\eqref{eq:sparse-spacing}, we have \(p/b\to(1+\eta)s/z<1\), and therefore
\(c_A<p<b<c_B\) for large \(m\). Moreover, \(c_B=n^{-\beta+o(1)}\) by
\eqref{eq:sparse-spacing}, and \(q/c_B\) is bounded and bounded away from zero
for \(p\le q\le b\). Hence \(q(1-q)=n^{-\beta+o(1)}\) uniformly in
\(q\in[p,b]\), and Lemma~\ref{lem:sparse-projection} applies at every such
\(q\), with \(o(1)\) terms that do not depend on \(q\).

Let \(X=\min(T_A,p)\). Since \(0\le T_A-X=(T_A-p)_+\le T_A\mathbf 1_{\{T_A>p\}}\),
Lemma~\ref{lem:sparse-upper} gives
\[
 \mathbb E(T_A-X)^2\le\mathbb E\bigl[T_A^2\mathbf 1_{\{T_A>p\}}\bigr]=o(V_A).
\]
The variable \(X=[T_A]_{[0,p]}\) is determined by the variables \(U_j\) clipped
to \([0,p]\). Let \(f=\mathbb E[X\mid E(p)]\), and write
\[
 X-\mathbb EX=P_{1:K-1}f+Y,\qquad Y=(X-f)+P_{\ge K}f .
\]
The three functions \(P_{1:K-1}f\), \(P_{\ge K}f\) and \(X-f\) are orthogonal:
the first two are the components of \(f-\mathbb EX\) with disjoint sets of
degrees, and \(X-f\) is orthogonal to every function of \(E(p)\). Hence
\[
 \|Y\|_2^2\le\Var X\le V_A,
\]
where the last inequality holds because clipping is 1-Lipschitz, as in the
proof of Lemma~\ref{lem:central}. We decompose
\[
 \Cov(T_A,T_B)=\Cov(T_A-X,T_B)+\Cov(P_{1:K-1}f,T_B)+\Cov(Y,T_B),
\]
and we bound the three terms in turn.

By the Cauchy--Schwarz inequality, the first term is at most
\(\|T_A-X\|_2\sqrt{V_B}=o(\sqrt{V_AV_B})\) in absolute value. For the second,
\(p\) is an endpoint of \([0,p]\), so \eqref{eq:sparse-threshold-proj} with
\(j=K-2\) and \(\Var f\le\Var X\le V_A\) give
\(\|P_{1:K-1}f\|_2^2\le n^{-\lambda/2+o(1)}\sqrt{V_A}\). Hence
\[
 |\Cov(P_{1:K-1}f,T_B)|\le\|P_{1:K-1}f\|_2\sqrt{V_B}
 \le n^{-\lambda/4+o(1)}V_A^{1/4}V_B^{1/2}
 \le n^{-\lambda/4+o(1)}(V_A+V_B)^{3/4}.
\]
Applying the inequality \(x^{1/4}y^{3/4}\le x+y\) with
\(x=(4/\delta)^3n^{-\lambda+o(1)}\) and \(y=(\delta/4)(V_A+V_B)\), we obtain
\[
 |\Cov(P_{1:K-1}f,T_B)|\le\frac\delta4(V_A+V_B)+\frac{64}{\delta^3}\,n^{-\lambda+o(1)} .
\]

To bound the third term, we first note that \(Y\) is determined by the
variables \(U_j\) clipped to \([0,p]\), and that
\(\mathbb E[Y\mid E(p)]=P_{\ge K}f\) has no components of degree less than
\(K\). Let \(p<q<1\), let \(G\) be determined by the variables \(U_j\) clipped
to \([q,1]\), and put \(g=\mathbb E[G\mid E(q)]\). By Lemma~\ref{lem:windows},
\[
 \Cov(Y,G)=\sum_{|S|\ge K}\rho^{|S|}\,\widehat f_p(S)\,\widehat g_q(S),
 \qquad\rho^2=\frac{p(1-q)}{q(1-p)}\le\frac pq .
\]
Since \(\rho^{|S|}\le(p/q)^{K/2}\) for \(|S|\ge K\), the Cauchy--Schwarz
inequality and Parseval's identity give
\begin{equation}\label{eq:sparse-damping}
 |\Cov(Y,G)|\le\Bigl(\frac pq\Bigr)^{K/2}\|P_{\ge K}f\|_2\sqrt{\Var g}
 \le\Bigl(\frac pq\Bigr)^{K/2}\sqrt{V_A\Var G}.
\end{equation}
For \(q=p\), \eqref{eq:sparse-damping} follows directly from the
Cauchy--Schwarz inequality and \(\|Y\|_2\le\sqrt{V_A}\).

Next, we show that \(T_B\) is unlikely to be at most \(b\). If \(T_B\le b\),
then \(T_B-c_B\le-(1-z)c_B\), so Chebyshev's inequality and
Lemma~\ref{lem:relative-sparse} give
\[
 h_B(b)=\Pr(T_B\le b)\le\frac{V_B}{(1-z)^2c_B^2}=o(1).
\]
For \(p\le q\le b\), we have \(h_B(q)\le h_B(b)\), and \eqref{eq:sparse-slope}
with \(j=K-2\) gives
\[
 q\,h_B'(q)\ge(K-o(1))\,\frac{1-h_B(q)}{1-q}\,h_B(q)\ge(K-\varepsilon_n)\,h_B(q),
\]
where \(\varepsilon_n\to0\) does not depend on \(q\), since
\((1-h_B(q))/(1-q)\ge1-h_B(b)=1-o(1)\). Hence the derivative of
\(h_B(q)/q^{K-\varepsilon_n}\) is nonnegative on \([p,b]\), and comparing the
values of this function at \(q\) and \(b\) gives
\[
 h_B(q)\le\Bigl(\frac qb\Bigr)^{K-\varepsilon_n}h_B(b),\qquad p\le q\le b .
\]
Since \(b/p\) has a finite limit, \((b/q)^{\varepsilon_n}\le(b/p)^{\varepsilon_n}=1+o(1)\)
uniformly in \(q\). Taking square roots and using the bound on \(h_B(b)\), we
obtain
\begin{equation}\label{eq:sparse-lower-tail}
 \sqrt{h_B(q)}\le(1+o(1))\frac{\sqrt{V_B}}{(1-z)c_B}\Bigl(\frac qb\Bigr)^{K/2},
 \qquad p\le q\le b .
\end{equation}

We now write
\[
 T_B=\max(T_B,b)-\int_0^b\mathbf 1_{\{T_B\le q\}}\,dq ,
\]
which holds because the integral equals \((b-T_B)_+\). The first term is
\(T_B\) clipped to \([b,1]\), so it is determined by the variables \(U_j\)
clipped to \([b,1]\), and its variance is at most \(V_B\). Hence
\eqref{eq:sparse-damping} with \(q=b\) gives
\[
 |\Cov(Y,\max(T_B,b))|\le\Bigl(\frac pb\Bigr)^{K/2}\sqrt{V_AV_B}.
\]
The indicator \(\mathbf 1_{\{T_B\le q\}}\) is determined by \(E(q)\), and its
variance is at most \(h_B(q)\). For \(p\le q\le b\), \eqref{eq:sparse-damping}
and \eqref{eq:sparse-lower-tail} give
\[
 \bigl|\Cov\bigl(Y,\mathbf 1_{\{T_B\le q\}}\bigr)\bigr|
 \le\Bigl(\frac pq\Bigr)^{K/2}\sqrt{V_A\,h_B(q)}
 \le(1+o(1))\frac{\sqrt{V_AV_B}}{(1-z)c_B}\Bigl(\frac pb\Bigr)^{K/2},
\]
since \((p/q)^{K/2}(q/b)^{K/2}=(p/b)^{K/2}\). For \(0\le q<p\), the
Cauchy--Schwarz inequality, \(h_B(q)\le h_B(p)\) and \eqref{eq:sparse-lower-tail}
with \(q=p\) give the same bound. Integrating over \(q\in[0,b]\) and using
\(b=zc_B\), we obtain
\[
 |\Cov(Y,T_B)|
 \le\Bigl(1+(1+o(1))\frac z{1-z}\Bigr)\Bigl(\frac pb\Bigr)^{K/2}\sqrt{V_AV_B}
 =\frac{1+o(1)}{1-z}\Bigl(\frac pb\Bigr)^{K/2}\sqrt{V_AV_B} .
\]

Combining the three bounds, and using \(p/b\to(1+\eta)s/z\) and the choice of
\(\eta\), we obtain, for large \(m\),
\[
 \Cov(T_A,T_B)\le\Bigl(\frac{(s/z)^{K/2}}{1-z}+\frac\delta2+o(1)\Bigr)\sqrt{V_AV_B}
 +\frac\delta4(V_A+V_B)+\frac{64}{\delta^3}\,n^{-\lambda+o(1)} .
\]
Since \(\sqrt{V_AV_B}\le(V_A+V_B)/2\), the right side is at most that of
\eqref{eq:cov} for large \(m\).

Finally, by \eqref{eq:mid-var},
\[
 V_C\le\tfrac14(V_A+V_B)+\tfrac12\Cov(T_A,T_B)+\mathbb EJ(T_A,T_B).
\]
By \eqref{eq:cov}, the second term is at most
\[
 \frac{(s/z)^{K/2}}{2(1-z)}\sqrt{V_AV_B}+\frac\delta2(V_A+V_B)
 +\frac12n^{-\lambda+\delta},
\]
and, by Lemma~\ref{lem:sparse-upper}, the third is at most
\((\delta/2)(V_A+V_B)\) for large \(m\). Adding these bounds gives
\eqref{eq:deviation-rec}.
\end{proof}

\subsection{A uniform variance bound over all orders}\label{sec:recursion}

To reduce to orders \(r\ge(m-1)/2\), we use duality. The dual code of a
binary linear code \(D\) of length \(n\) is
\[
 D^\perp=\Bigl\{b\in\mathbb F_2^n:\ \sum_{j=1}^na_jb_j=0\ \text{for all }a\in D\Bigr\}.
\]
By the duality theorem for EXIT functions on the BEC~\cite[Thm.~4,
Eq.~(63)]{akt}, for every coordinate \(i\) and \(0<p<1\),
\begin{equation}\label{eq:dual-threshold}
 h_{D,i}(p)+h_{D^\perp,i}(1-p)=1,\qquad
 T_{D^\perp}\overset{\rm d}=1-T_D,\qquad V_{D^\perp}=V_D ,
\end{equation}
where the last two identities follow from the first by
Lemma~\ref{lem:area}. For \(r<m\), we have
\(C_{m,r}^\perp=C_{m,m-1-r}\)~\cite[Ch.~13]{macwilliams-sloane}. Consequently,
\(V_{m,r}=V_{m,m-1-r}\) for \(0\le r<m\).

Fix \(0<\epsilon<1\). For \(0\le r<m\), set
\[
 t_{m,r}=2^{-m}\binom{m-1}{r},\qquad W_{m,r}=2^{-(1-\epsilon)m}\sqrt{t_{m,r}},
 \qquad M_m=\max_{0\le r<m}\frac{V_{m,r}}{W_{m,r}}.
\]
We prove Theorem~\ref{thm:main}(i) by showing that \(M_m\) is bounded. \new{We use \(t_{m,r}\) rather than \(\pi_{m,r}\) because it has the same
symmetry \(r\leftrightarrow m-1-r\) as the variance. Its ratios
\(t_{m-1,r}/t_{m,r}=2(m-1-r)/(m-1)\) and \(t_{m-1,r-1}/t_{m,r}=2r/(m-1)\)
determine the coefficient of \(M_{m-1}\) obtained by dividing the bounds of
Lemmas~\ref{lem:central} and~\ref{lem:deviation} by \(W_{m,r}\).} When \(r/m\to\alpha\in(1/2,1)\), the
term \((1/4+\delta)(V_A+V_B)\) in \eqref{eq:deviation-rec} contributes
\(2^{-\epsilon}(\sqrt{1-\alpha}+\sqrt\alpha)/\sqrt2\) to the limit of this
coefficient, up to a multiple of \(\delta\), and this is less than
\(2^{-\epsilon}\). The next lemma chooses \(K\) and \(z\) so that adding the
covariance term keeps the coefficient below \(2^{-\epsilon}\).

\begin{lemma}[Choice of Fourier cutoff]\label{lem:parameters}
Suppose \(1/2<\alpha<1\), \(\beta=1-h_2(\alpha)<2/3\), and set
\[
 s=\frac{1-\alpha}{\alpha},\qquad
 u=\frac{1-\sqrt{s}}{1+\sqrt{s}},\qquad K=\lceil u^{-2}\rceil,\qquad z=e^{-u}.
\]
Then \(s<z<1\), \(L_{K-2}(\beta)<\beta/2<1-\beta\), and
\begin{equation}\label{eq:cutoff-contraction}
 \frac{\sqrt{1-\alpha}+\sqrt\alpha}{\sqrt2}
 +[4\alpha(1-\alpha)]^{1/4}\frac{(s/z)^{K/2}}{1-z}<1 .
\end{equation}
\end{lemma}
The proof is given in Appendix~\ref{app:parameters}. The cutoff \(K\) is chosen to be \emph{(i)} large
enough for \eqref{eq:cutoff-contraction} to hold, and \emph{(ii)} small enough for
\(L_{K-2}(\beta)<\beta/2\). 

\begin{lemma}[Uniform induction over the order]\label{lem:uniformvariance}
For every \(2^{-\epsilon}<\theta<1\), all sufficiently large \(m\)
satisfy \(M_m\le\theta M_{m-1}+1\).
\end{lemma}
\new{The proof is given in Appendix~\ref{app:parameters}. The idea is to use
duality to restrict to orders \(r\ge(m-1)/2\), to pass to a subsequence with
\(r/m\to\alpha\), and to use the bound that fits each regime. If
\(1-h_2(\alpha)\ge2/3\), which includes \(\alpha=1\), the crude bound
\(V_{m,r}\le(1-R_{m,r})^2\) of Lemma~\ref{lem:threshold-moment} suffices.
Otherwise, the recurrence of Lemma~\ref{lem:central} (for \(\alpha=1/2\)) or of
Lemma~\ref{lem:deviation} with the parameters of Lemma~\ref{lem:parameters} (for
\(1/2<\alpha<1\)), divided by \(W_{m,r}\), gives the claim.}

\begin{proof}[Proof of Theorem~\ref{thm:main}\textup{(i)}]
Fix \(\theta\in(2^{-\epsilon},1)\). By Lemma~\ref{lem:uniformvariance}, there
is \(m_0\) such that \(M_m\le\theta M_{m-1}+1\) for all \(m>m_0\). Let
\(M=\max\{M_1,\dots,M_{m_0},1/(1-\theta)\}\). If \(m>m_0\) and
\(M_{m-1}\le M\), then \(M_m\le\theta M+1\le M\), since \(M\ge1/(1-\theta)\).
By induction, \(M_m\le M\) for all \(m\ge1\). For \(0\le r<m\), this gives
\[
 V_{m,r}\le M\,W_{m,r}=M\,2^{-(1-\epsilon)m}\sqrt{t_{m,r}}
 \le M\,N^{-1+\epsilon}\sqrt{\pi_{m,r}},
\]
since \(t_{m,r}=(1-r/m)\pi_{m,r}\le\pi_{m,r}\). For \(r=m\), the code is
\(\mathbb F_2^N\), whose extrinsic thresholds are all zero, so that
\(V_{m,m}=0\). This proves Theorem~\ref{thm:main}(i) with \(C_\epsilon=M\).
\end{proof}

\section{Concluding remarks}\label{sec:conclusion}
We have shown that RM codes achieve a scaling exponent arbitrarily close to
the optimal value of $2$ on the BEC under MAP decoding: at rates bounded away
from zero and one, the gap to capacity at any fixed block error probability
is \(N^{-1/2+o(1)}\) (Theorem~\ref{thm:main}). Moreover, RM codes have a
polynomial gap to capacity that is uniform over all orders
(Corollary~\ref{cor:all-orders}), which resolves the conjecture of
B{\l}asiok, Lou, Rosen and Sudan~\cite[Conjecture~14]{blrs}. Both results
rely on a bound of \(N^{-1+o(1)}\) on the variance of the extrinsic
threshold, which holds at every order. \new{We prove this bound by induction along the Plotkin decomposition of
\(\RM(m,r)\) into \(A=\RM(m-1,r)\) and \(B=\RM(m-1,r-1)\). Up to a small error,
the variance of the threshold of \(\RM(m,r)\) is at most
\((V_A+V_B)/4+\Cov(T_A,T_B)/2\), where \(T_A\) and \(T_B\) are the thresholds of
\(A\) and \(B\) at the same coordinate and \(V_A\) and \(V_B\) are their
variances. Without the covariance term, the variance would thus roughly halve
each time the length doubles, which gives the rate \(N^{-1}\). The two
thresholds are correlated, since they are computed from the same erasures, but
they concentrate around different means, and, combining Fourier analysis with
the symmetries of RM codes, we show that their covariance is small enough for
the induction to go through.}

One interesting open direction, now that RM codes are known to have an optimal scaling exponent (at least on the BEC), is to investigate efficient decoding mechanisms—namely, BEC decoders running in $o(N^3)$ time, ideally $O(N \log N)$, and polynomial-time decoders for other BMS channels such as the BSC that provably succeed at all rates below channel capacity.

\paragraph{Use of AI.}
Over several weeks, we worked with AI language models to develop and
refine the proofs in this paper. The models contributed substantially
to the arguments. We also drew on our own ideas and on helpful
suggestions from colleagues. We take full responsibility for the paper.

\appendix
\section{Deferred proofs}\label{app:proofs}

\subsection{Polynomial gap uniform over all orders}\label{app:decoding}

\begin{proof}[Proof of Corollary~\ref{cor:all-orders}]
\new{If \(1-R_{m,r}\le N^{-\gamma}\), then \(p=0\) and there is nothing to
prove, so we assume that \(p=1-R_{m,r}-N^{-\gamma}>0\); in particular,
\(r<m\). We use~\eqref{eq:weight-split} with a threshold that
depends on the order. Put
\[
 b=\lceil m^{2/3}\rceil,\qquad
 W=\max\bigl\{1,\,2^{\min\{m,2(m-r)\}-b}\bigr\},
 \qquad\text{so that}\qquad \frac NW\le2^{(2r-m)_++b}.
\]
Indeed, if \(\min\{m,2(m-r)\}\ge b\), then \(N/W=2^{\max\{0,2r-m\}+b}\); otherwise
\(W=1\) and, since \(b\le m\), we have \(2(m-r)<b\), so that
\((2r-m)_++b>m\). By~\eqref{eq:weighted-bit} with \(\Delta=N^{-\gamma}\) and
\(p\le1-R_{m,r}\), the bound~\eqref{eq:weight-split} gives, for every
\(0<\epsilon<1\),
\begin{equation}\label{eq:all-orders-split}
 P_{\rm block}(p)\le\sum_{1\le w\le W}A_wp^w
   +C_\epsilon N^{-1+\epsilon+2\gamma}\,2^{(2r-m)_++b}\,(1-R_{m,r})\sqrt{\pi_{m,r}}.
\end{equation}

\emph{Codewords of low weight.} We show that the sum
in~\eqref{eq:all-orders-split} tends to zero faster than any power of \(N\),
uniformly in \(r\). Since \(\RM(m,r)\) has minimum distance \(2^{m-r}\), only
the weights \(2^{m-r}\le w\le W\) contribute, and we may assume that this
range is not empty. Then \(\min\{m,2(m-r)\}-b\ge m-r\), which gives
\(m-r\ge b\) if \(2r\ge m\), and \(r\ge b\) if \(2r<m\). In both cases,
\[
 r\ge b\qquad\text{and}\qquad m-r\ge b.
\]
Fix a weight \(w\) in this range and put \(\ell=m-\lceil\log_2w\rceil-1\). From
\(2^{m-r}\le w\le W\) we obtain
\[
 (2r-m)_++b-1\le\ell\le r-1,\qquad 2^{m-\ell}\le4w,\qquad
 \frac wN\le2^{-\ell-1},
\]
and, in particular, \(1\le\ell\le r-1\) for \(m\ge2\). The number of codewords
of \(\RM(m,r)\) of weight at most \(2^{-\ell-1}N\) is bounded
in~\cite[Lemma~5]{kkmpu16}, which we apply with its parameter
\(\varepsilon\) equal to \(1/2\): for a universal constant \(c_0\),
\[
 \log_2A_w\le c_0(r+2)^2\bigl(m\ell+2^{m-\ell}R_{m-\ell,r-\ell}\bigr).
\]
Since \(r+2\le2m\), \(\ell\le m\) and \(2^{m-\ell}\le4w\), this gives, for a
universal constant \(C_0\),
\begin{equation}\label{eq:low-weight-count}
 \log A_w\le C_0\bigl(m^4+m^2wR_{m-\ell,r-\ell}\bigr).
\end{equation}
We claim that, uniformly over the orders and weights under consideration,
\begin{equation}\label{eq:low-weight-claims}
 m^2R_{m-\ell,r-\ell}=o(R_{m,r})\qquad\text{and}\qquad m^4=o(R_{m,r}w).
\end{equation}

For the first claim, suppose first that \(2r\le m\). There are \(2^mR_{m,r}\)
subsets of \([m]\) of size at most \(r\), and \(2^{m-\ell}R_{m-\ell,r-\ell}\) of them contain a
given set of size \(\ell\). Hence \(2^{-\ell}R_{m-\ell,r-\ell}/R_{m,r}\) is the probability that a
uniformly random subset of \([m]\) of size at most \(r\) contains a given set
of size \(\ell\). Given that the random subset has size \(s\le r\), this
probability is \(\prod_{j=0}^{\ell-1}\frac{s-j}{m-j}\le
\prod_{j=0}^{\ell-1}\frac{r-j}{m-j}\). Using \(2(r-j)\le m-2j\) and
\((m-2j)/(m-j)\le1-j/m\), we obtain
\[
 \frac{R_{m-\ell,r-\ell}}{R_{m,r}}\le\prod_{j=0}^{\ell-1}\frac{2(r-j)}{m-j}
 \le\prod_{j=0}^{\ell-1}\Bigl(1-\frac jm\Bigr)\le e^{-\ell(\ell-1)/(2m)} .
\]
Suppose next that \(2r>m\). Then \(R_{m,r}\ge1/2\), and \(\ell\ge2r-m+b-1\) gives
\(r-\ell\le(m-\ell)/2-(b-1)/2\). Since \(R_{m-\ell,r-\ell}\) is the probability that a
binomial random variable with parameters \(m-\ell\) and \(1/2\) is at most
\(r-\ell\), Hoeffding's inequality gives
\[
 \frac{R_{m-\ell,r-\ell}}{R_{m,r}}\le2R_{m-\ell,r-\ell}\le2e^{-(b-1)^2/(2(m-\ell))}\le2e^{-(b-1)^2/(2m)} .
\]
As \(\ell\ge b-1\ge m^{2/3}-1\), in both cases
\(R_{m-\ell,r-\ell}/R_{m,r}\le2e^{3/2}e^{-m^{1/3}/2}\), which proves the first claim. For the
second claim, if \(2r\le m\), then \(R_{m,r}\ge\pi_{m,r}=2^{-m}\binom mr\) and
\(w\ge2^{m-r}\), so
\[
 R_{m,r}w\ge2^{-r}\binom mr\ge2^{-r}\binom{2r}{r}\ge\frac{2^r}{2r+1}
 \ge\frac{2^b}{2m+1};
\]
if \(2r>m\), then \(R_{m,r}\ge1/2\) and \(w\ge2^{m-r}\ge2^b\), so
\(R_{m,r}w\ge2^{b-1}\). As \(b\ge m^{2/3}\), in both cases
\(R_{m,r}w\ge2^{m^{2/3}}/(2m+1)\), which proves
the second claim.

By~\eqref{eq:low-weight-count} and~\eqref{eq:low-weight-claims},
\(\log A_w\le R_{m,r}w/2\) for all sufficiently large \(m\), uniformly over the
orders and weights under consideration. Since \(p\le1-R_{m,r}\le e^{-R_{m,r}}\),
we have \(p^w\le e^{-R_{m,r}w}\), and therefore
\[
 \sum_{1\le w\le W}A_wp^w\le\sum_{2^{m-r}\le w\le W}e^{-R_{m,r}w/2}
 \le N\exp\Bigl(-\frac{2^{m^{2/3}}}{2(2m+1)}\Bigr),
\]
which tends to zero faster than any power of \(N\), uniformly in \(r\).

\emph{From bits to blocks.} It remains to bound the second term
of~\eqref{eq:all-orders-split}. Let \(B\) be a binomial random variable with
parameters \(m\) and \(1/2\), so that \(1-R_{m,r}=\Pr(B>r)\) and
\(\pi_{m,r}=\Pr(B=r)\). Since \(2^{4r/3}\le2^{4j/3}\) for \(j\ge r\), both
\(2^{4r/3}(1-R_{m,r})\) and \(2^{4r/3}\pi_{m,r}\) are at most
\[
 \mathbb E\,2^{4B/3}=\Bigl(\frac{1+2^{4/3}}{2}\Bigr)^m,
\]
and therefore
\[
 2^{2r-m}(1-R_{m,r})\sqrt{\pi_{m,r}}
 =N^{-1}\bigl(2^{4r/3}(1-R_{m,r})\bigr)\bigl(2^{4r/3}\pi_{m,r}\bigr)^{1/2}
 \le N^{-1}\Bigl(\frac{1+2^{4/3}}{2}\Bigr)^{3m/2}=N^{1-2\Gamma}.
\]
Moreover, \((1-R_{m,r})\sqrt{\pi_{m,r}}\le1\le N^{1-2\Gamma}\) and \(2^b=N^{o(1)}\). Hence the second
term of~\eqref{eq:all-orders-split} is at most
\(C_\epsilon N^{-2(\Gamma-\gamma)+\epsilon+o(1)}\) for every order, and at most
\(C_\epsilon N^{-(1-2\gamma)+\epsilon+2\eta_m+o(1)}\) for the orders with
\(r\le(1/2+\eta_m)m\), for which \((2r-m)_+\le2\eta_mm\). The first statement
of the corollary follows by choosing \(0<\epsilon<2(\Gamma-\gamma)\), and the
second by choosing \(0<\epsilon<1-2\gamma\).}
\end{proof}

\subsection{Low Fourier degrees and fourth moments}\label{app:windows}

\begin{proof}[Proof of Lemma~\ref{lem:fourth-moment-projection}]
Since \(f\) is monotone, the differences \(f(x^{i\to1})-f(x^{i\to0})\) have
the same sign for all \(i\) and \(x\). Expanding \(f\) in the Fourier basis,
and using that \(\chi_{\{i\}}^p\) changes by \(1/\sqrt{p(1-p)}\) when \(x_i\) is
switched from zero to one, we obtain
\[
 B_i=\pm\frac1{\sqrt{p(1-p)}}\sum_{S:\,i\in S}\widehat f_p(S)\,\chi^p_{S\setminus\{i\}},
\]
with a sign that does not depend on \(i\). For \(0\le s\le1\), let
\(H_i(s)\) be the function \(x\mapsto\mathbb E\,B_i(y)\), where, independently
for each coordinate \(k\), \(y_k=x_k\) with probability \(\sqrt s\) and
\(y_k\) is a fresh Bernoulli(\(p\)) bit otherwise. This averaging multiplies
each \(\chi^p_S\) by \(s^{|S|/2}\), so by Parseval
\[
 p(1-p)\|P_{0:j}H_i(s)\|_2^2=\sum_{S:\,i\in S,\ |S|\le j+1}s^{|S|-1}\widehat f_p(S)^2 .
\]
When we sum over \(i\), each \(S\) appears \(|S|\) times, and
\(\int_0^1|S|s^{|S|-1}\,ds=1\). Hence
\begin{equation}\label{eq:smooth-drops}
 \|P_{1:j+1} f\|_2^2
 = p(1-p)\sum_i\int_0^1\|P_{0:j}H_i(s)\|_2^2\,ds,\qquad
 \Var_p f=p(1-p)\sum_i\int_0^1\|H_i(s)\|_2^2\,ds ,
\end{equation}
where the second identity follows in the same way without the projection.
Now fix \(i\) and \(s\), write \(H=H_i(s)\), and assume \(P_{0:j}H\ne0\).
The function \(Q=P_{0:j}H/\|P_{0:j}H\|_2\) is a polynomial of degree at most
\(j\) in the coordinates other than \(i\), with the symmetries of \(B_i\), so
\(\|Q\|_4\le A_j\) by assumption. Since \(P_{0:j}\) is an orthogonal
projection, \(\|P_{0:j}H\|_2=\mathbb E_p[HQ]\). By H\"older's inequality,
\(\mathbb E_p[HQ]\le\|H\|_{4/3}\|Q\|_4\le A_j\|H\|_{4/3}\). Applying H\"older's
inequality once more,
\(\mathbb E_p|H|^{4/3}\le(\mathbb E_p|H|)^{2/3}(\mathbb E_pH^2)^{1/3}\), that is,
\(\|H\|_{4/3}^2\le\|H\|_1\|H\|_2\). Therefore
\[
 \|P_{0:j}H\|_2^2\le A_j^2\|H\|_1\|H\|_2 .
\]
Since \(H\ge0\), \(\|H\|_1=\mathbb E_p B_i\). Cauchy--Schwarz over
\((i,s)\) in \eqref{eq:smooth-drops} now gives
\[
\begin{aligned}
 \|P_{1:j+1}f\|_2^2
 &\le A_j^2 p(1-p)\sum_i\int_0^1(\mathbb E_p B_i)\|H_i(s)\|_2\,ds\\
 &\le A_j^2
 \left(p(1-p)\sum_i(\mathbb E_p B_i)^2\right)^{1/2}
 \left(p(1-p)\sum_i\int_0^1\|H_i(s)\|_2^2\,ds\right)^{1/2}.
\end{aligned}
\]
By monotonicity, \(|\widehat f_p(\{i\})|=\sqrt{p(1-p)}\,\mathbb E_pB_i\), so the
first factor is \(\bigl(\sum_{|S|=1}\widehat f_p(S)^2\bigr)^{1/2}\). The second factor is
\(\sqrt{\Var_p f}\) by \eqref{eq:smooth-drops}. This proves
\eqref{eq:pivot-dual}.
\end{proof}

\begin{proof}[Proof of Lemma~\ref{lem:overlap-fourth}]
Let \(X\) be a vector of \(\ell\) independent Bernoulli(\(p\)) bits, and let
\(\chi_i=(X_i-p)/\sqrt{p(1-p)}\) be the standardized bits, which have mean zero
and variance one. By the definition of the Fourier basis, \(Q=q(\chi)\) for
the multilinear polynomial
\[
 q(z)=\sum_{|S|\le j}a_S\prod_{i\in S}z_i,\qquad a_S=\widehat Q_p(S).
\]
We first symmetrize. Let \(X'\) be an independent copy of \(X\), with
standardized bits \(\chi_i'\), and put \(\xi_i=\chi_i-\chi_i'\). Given \(X\),
the \(\chi_i'\) are independent with mean zero, so
\(\mathbb E[\prod_{i\in S}\xi_i\mid X]=\prod_{i\in S}\chi_i\) for every \(S\),
and hence \(\mathbb E[q(\xi)\mid X]=q(\chi)=Q\). By Jensen's inequality,
\(\mathbb E_pQ^4\le\mathbb E\,q(\xi)^4\), so it suffices to bound the fourth
moment of \(q(\xi)\).

Swapping \(\chi_i\) with \(\chi_i'\) reverses the sign of \(\xi_i\)
without changing its magnitude. Thus, conditional on their magnitudes,
the \(\xi_i\) have independent fair signs. For independent fair signs
\(\varepsilon_i\),
\[
 \left\|\sum_S b_S\prod_{i\in S}\varepsilon_i\right\|_4^2
 \le \sum_S 3^{|S|} b_S^2 .
\]
Indeed, \(\mathbb E_\varepsilon(a+\varepsilon b)^4\le(a^2+3b^2)^2\).
Splitting a polynomial as \(A+\varepsilon B\) and applying the \(L^2\)
triangle inequality yields \(\|A+\varepsilon B\|_4^2\le\|A\|_4^2+3\|B\|_4^2\),
which iterates to the display.

We apply this inequality to \(q(\xi)\). Write \(\varepsilon_i\) for the sign
of \(\xi_i\), so that \(\xi_i=\varepsilon_i|\xi_i|\) and
\[
 q(\xi)=\sum_S b_S\prod_{i\in S}\varepsilon_i,\qquad
 b_S=a_S\prod_{i\in S}|\xi_i| .
\]
Conditionally on the magnitudes \(|\xi_i|\), the coefficients \(b_S\) are
fixed and the \(\varepsilon_i\) are independent fair signs. The inequality
above, raised to the square, therefore gives
\[
 \mathbb E\bigl[q(\xi)^4\bigm|(|\xi_i|)_i\bigr]
 \le\Bigl(\sum_S3^{|S|}b_S^2\Bigr)^2
 =\sum_{S,S'}3^{|S|+|S'|}a_S^2a_{S'}^2
   \prod_{i\in S}\xi_i^2\prod_{i\in S'}\xi_i^2 .
\]
We now take the expectation over the magnitudes. The \(\xi_i\) are
independent across coordinates, and the last product contains \(\xi_i^2\)
for each \(i\) in exactly one of \(S\) and \(S'\), and \(\xi_i^4\) for each
\(i\in S\cap S'\). Moreover, \(\xi_i=0\) when \(X_i=X_i'\), and otherwise
\(|\xi_i|=(p(1-p))^{-1/2}\). Since the two bits differ with probability \(2p(1-p)\),
we get \(\mathbb E\xi_i^2=2\) and \(\mathbb E\xi_i^4=2/(p(1-p))\). Hence, for fixed
\(S\) and \(S'\),
\[
 \mathbb E\Bigl[\prod_{i\in S}\xi_i^2\prod_{i\in S'}\xi_i^2\Bigr]
 =2^{|S\cup S'|}(p(1-p))^{-|S\cap S'|},
\]
and, using \(\mathbb E_pQ^4\le\mathbb E\,q(\xi)^4\),
\[
 \mathbb E_pQ^4\le
 \sum_{S,S'}a_S^2a_{S'}^2\,
 3^{|S|+|S'|}2^{|S\cup S'|}(p(1-p))^{-|S\cap S'|}.
\]
Finally, by Parseval, \(\|Q\|_2^2=\sum_Sa_S^2\), so the weights
\(a_S^2/\|Q\|_2^2\) are exactly the probabilities with which \(S\) and \(S'\)
are sampled in the statement. Dividing by \(\|Q\|_2^4\) therefore gives
\[
 \frac{\|Q\|_4^4}{\|Q\|_2^4}
 \le\mathbb E\bigl[3^{|S|+|S'|}2^{|S\cup S'|}(p(1-p))^{-|S\cap S'|}\bigr],
\]
where \(S\) and \(S'\) are sampled independently as in the statement. Since
\(|S|,|S'|\le j\), we have \(3^{|S|+|S'|}\le3^{2j}\) and
\(2^{|S\cup S'|}\le2^{2j}\), so the right side is at most
\(6^{2j}\,\mathbb E\,(p(1-p))^{-|S\cap S'|}\). This proves
\eqref{eq:overlap-fourth}.
\end{proof}

\subsection{Orders close to \texorpdfstring{\(m/2\)}{m/2}}\label{app:central}

\begin{proof}[Proof of Lemma~\ref{lem:central-spacing}]
Replacing \(r\) by \(m-1-r\) replaces \(c\) by \(1-c\) and \(r/m\) by
\(1-r/m+o(1)\), and it leaves \(t\) and \(d\) unchanged. As the lemma is
unchanged when \(\alpha\) is replaced by \(1-\alpha\), we may assume that
\(2r\ge m-1\). Then \(c\) is the probability that a binomial random variable
with parameters \(m\) and \(1/2\) is at least \(r+1>m/2\), so \(c\le1/2\) and
\(d=c\). The binomial tail estimate in~\cite[Thm.~2]{mckay} gives
\[
 d=\sqrt m\,t\,M(x)\,e^{O(m^{-1/2})},\qquad x=\frac{2r+2-m}{\sqrt m},
\]
where \(M(x)=e^{x^2/2}\int_x^\infty e^{-u^2/2}\,du\) is Mills' ratio. Since
\(M\) is positive and continuous on \([0,\infty)\) and
\(x/(1+x^2)\le M(x)\le1/x\) for \(x>0\)~\cite{gordon}, we have
\(M(x)\asymp1/(1+x)\), and \(xM(x)\to1\) as \(x\to\infty\). Hence
\begin{equation}\label{eq:t-over-d}
 \frac td\asymp\frac{1+x}{\sqrt m}.
\end{equation}
Moreover, Stirling's formula gives \(t=2^{-m[1-h_2(r/m)]+O(\log m)}\).

If \(r/m\to\alpha\ne1/2\), then \(\alpha>1/2\) and \(x/\sqrt m\to2\alpha-1\).
Thus \(x\to\infty\) and
\[
 \frac td\sim\frac1{\sqrt m\,M(x)}\sim\frac x{\sqrt m}\longrightarrow2\alpha-1.
\]
In particular, \(d\asymp t\), so
\(d=2^{-m[1-h_2(\alpha)]+o(m)}=n^{-[1-h_2(\alpha)]+o(1)}\).

If \(r/m\to1/2\), then \(x=o(\sqrt m)\), so \(t=o(d)\)
by~\eqref{eq:t-over-d}. Since \(1-h_2(r/m)=O((2r/m-1)^2)\) and \(t\le d\)
for large \(m\), the estimate of \(t\) gives
\(\log(2/d)\le\log(2/t)=O(\log m+x^2)\). As \(\log n\asymp m\),
\eqref{eq:t-over-d} shows that the left side of~\eqref{eq:central-scale} is
at least a constant times
\[
 \frac{(1+x)\sqrt m}{\log m+x^2}.
\]
This tends to infinity because \(x=o(\sqrt m)\): it is at least
\(\sqrt m/(2\log m)\) if \(x^2\le\log m\), and at least \(\sqrt m/(2x)\)
otherwise.
\end{proof}

\begin{proof}[Proof of Lemma~\ref{lem:central-clip}]
Without loss of generality, we assume that \(c_D\le1/2\). Indeed, if
\(c_D>1/2\), we replace \(T_D\) by \(1-T_D\), \(I_D\) by its reflection
\(\{1-x:x\in I_D\}\), and \(c\) by \(1-c\). This replaces \(c_D\) by
\(1-c_D<1/2\). It preserves the relations \(|c_D-c|=t\) and
\(d=\min(c,1-c)\), as well as the claims: the reflected interval lies in
\((0,1)\) if and only if \(I_D\) does, the variance does not change, and
clipping \(1-T_D\) to the reflected interval gives \(1-[T_D]_{I_D}\), so the
clipping error only changes sign. The only other property of \(T_D\) that we
use, a lower bound on the derivative of its distribution function, is also
preserved, as we show below.

Since \(|c_D-c|=t\) and \(c_D\le1/2\), we have \(|c_D-d|\le t\), and
\(t=o(d)\) by Lemma~\ref{lem:central-spacing}. Hence \(c_D\sim d\) and
\(L=t/2=o(c_D)\). In particular, \(I_D=[c_D-L,c_D+L]\) lies in \((0,1)\) for
large \(m\), which proves the first claim.

To prove the second claim, we first bound from below the derivative of the
distribution function \(G(p)=\Pr(T_D\le p)\). Recall that the EXIT function \(h_D(p)\) is the
probability that the bit at \(0\) cannot be decoded in \(D\) from the
nonzero coordinates outside \(E(p)\), that is, that \(E(p)\in\Omega_{D,0}\).
As noted before Lemma~\ref{lem:endpoint-drops}, the family \(\Omega_{D,0}\) is
increasing and invariant under a group of permutations of the \(n-1\) nonzero
coordinates that acts transitively on them. Hence, by~\cite[Def.~1.3 and Thm.~1.4]{rossignol}, there is an
absolute constant \(c_0>0\) such that, for \(0<p<1\),
\[
 h_D'(p)\ge\frac{c_0\log(n-1)}{p(1-p)\log(2/(p(1-p)))}\,h_D(p)\bigl(1-h_D(p)\bigr).
\]
By Lemma~\ref{lem:area}, \(h_D\) is the distribution function of the
original threshold \(T_D\). If \(c_D\le1/2\) from the start, then \(T_D\)
was not replaced and \(G=h_D\). If instead \(c_D>1/2\), then \(T_D\) was
replaced by \(1-T_D\) at the beginning of the proof, and
\(G(p)=1-h_D(1-p)\), as \(h_D\) is continuous. Since \(p(1-p)\) does not change when \(p\) is replaced by \(1-p\), in both
cases
\[
 G'(p)\ge\frac{c_0\log(n-1)}{p(1-p)\log(2/(p(1-p)))}\,G(p)\bigl(1-G(p)\bigr).
\]

We now bound the denominator in terms of \(c_D\). The function
\(x\mapsto x\log(2/x)\) is increasing on \((0,1/2]\). Since \(c_D\le1/2\), if
\(p(1-p)\le c_D\), this gives
\[
 p(1-p)\log\frac{2}{p(1-p)}\le c_D\log\frac{2}{c_D}.
\]
If \(p(1-p)>c_D\), then \(\log(2/(p(1-p)))<\log(2/c_D)\), and since
\(p(1-p)\le p\), we obtain
\[
 p(1-p)\log\frac{2}{p(1-p)}\le p\log\frac{2}{c_D}.
\]
In both cases,
\[
 p(1-p)\log\frac{2}{p(1-p)}\le(c_D+p)\log\frac{2}{c_D},
\]
and therefore
\begin{equation}\label{eq:central-slope}
 G'(p)\ge\frac{2\kappa}{c_D+p}\,G(p)\bigl(1-G(p)\bigr),\qquad
 \kappa=\frac{c_0\log(n-1)}{2\log(2/c_D)}.
\end{equation}
Since \(c_D\sim d\) and \(L=t/2\), \eqref{eq:central-scale} gives
\(\kappa L/c_D\to\infty\). As \(L=o(c_D)\), also \(\kappa\to\infty\).

Let \(T_D'\) be an independent copy of \(T_D\). Since \(T_D'\) is independent
of \(T_D\) and has mean \(c_D\), we have \(T_D-c_D=\mathbb E[T_D-T_D'\mid T_D]\).
Jensen's inequality for this conditional expectation gives
\[
 |T_D-c_D|=\bigl|\mathbb E[T_D-T_D'\mid T_D]\bigr|
 \le\mathbb E\bigl[|T_D-T_D'|\bigm| T_D\bigr],
\]
and taking expectations yields \(\mathbb E|T_D-c_D|\le\mathbb E|T_D-T_D'|\).
We now compute \(\mathbb E|T_D-T_D'|\). For fixed values of \(T_D\) and
\(T_D'\), the distance \(|T_D-T_D'|\) is the length of the interval between
them. A point \(p\) lies in this interval, with the lower endpoint included and
the upper endpoint excluded, precisely when \(T_D\le p<T_D'\) or
\(T_D'\le p<T_D\). By independence, each of these two disjoint events has
probability \(G(p)(1-G(p))\). Integrating their indicators over \(p\) and taking
expectations gives
\[
 \mathbb E|T_D-T_D'|
 =\int_0^1\bigl[\Pr(T_D\le p<T_D')+\Pr(T_D'\le p<T_D)\bigr]\,dp
 =2\int_0^1G(p)\bigl(1-G(p)\bigr)\,dp .
\]
By \eqref{eq:central-slope}, \(2G(p)(1-G(p))\le(c_D+p)G'(p)/\kappa\). Since
\(dG\) is the law of \(T_D\), integrating yields
\[
 \mathbb E|T_D-c_D|\le\mathbb E|T_D-T_D'|
 \le\frac1\kappa\int_{[0,1]}(c_D+p)\,dG(p)
 =\frac{c_D+\mathbb ET_D}{\kappa}=\frac{2c_D}{\kappa}=o(L),
\]
where the last step uses \(\kappa L/c_D\to\infty\).

Let \(l=c_D-L\) and \(u=c_D+L\) be the endpoints of \(I_D\), and write
\(S(p)=1-G(p)=\Pr(T_D>p)\). Both events \(T_D\le l\) and \(T_D>u\) require a
deviation of \(T_D\) of at least \(L\) from its mean. They are disjoint, so
Markov's inequality gives
\[
 G(l)+S(u)\le\Pr(|T_D-c_D|\ge L)\le\frac{\mathbb E|T_D-c_D|}{L}=o(1).
\]
In particular, \(G(l)\) and \(S(u)\) are at most \(1/2\) for all large \(m\).

Recall that the second claim concerns the clipping error
\(T_D-[T_D]_{I_D}\). This error vanishes when \(T_D\in I_D\), it equals \(T_D-u>0\) when
\(T_D>u\), and it equals \(T_D-l<0\) when \(T_D<l\). Hence its square is
\((T_D-u)_+^2+(l-T_D)_+^2\), and its mean square is small if \(T_D\) is unlikely
to lie far outside \(I_D\). We therefore bound, for \(s\ge0\), the probability
\(S(u+s)\) that \(T_D\) exceeds the upper endpoint \(u\) of \(I_D\) by more than
\(s\), and the probability \(G(l-s)\) that \(T_D\) lies at least \(s\) below the
lower endpoint \(l\). These are the upper and the lower tail of the distribution
of \(T_D\).

For the upper tail, let \(p\ge u\). Then monotonicity gives
\(G(p)\ge G(u)\ge1/2\), and dividing \eqref{eq:central-slope} by
\(S(p)=1-G(p)\) gives
\[
 -\frac{S'(p)}{S(p)}=\frac{G'(p)}{S(p)}\ge\frac{\kappa}{c_D+p}.
\]
Integrating from \(u\) to \(u+s\) and exponentiating yields, for \(s\ge0\),
\[
 S(u+s)\le S(u)\exp\Bigl(-\int_u^{u+s}\frac{\kappa}{c_D+p}\,dp\Bigr)
 =S(u)\Bigl(1+\frac{s}{c_D+u}\Bigr)^{-\kappa}.
\]
For the lower tail, let \(p\le l\). Then \(S(p)\ge S(l)\ge1/2\), and dividing
\eqref{eq:central-slope} by \(G(p)\) gives
\[
 \frac{G'(p)}{G(p)}\ge\frac{\kappa}{c_D+p}\ge\frac{\kappa}{c_D+l}.
\]
Integrating from \(l-s\) to \(l\) and exponentiating yields, for \(s\ge0\),
\[
 G(l-s)\le G(l)\exp\Bigl(-\int_{l-s}^{l}\frac{\kappa}{c_D+l}\,dp\Bigr)
 =G(l)e^{-\kappa s/(c_D+l)} .
\]
Here we integrated over values of \(p\) in \((0,1)\). The two bounds extend to
all \(s\ge0\) by continuity, since \(S(p)=0\) for \(p\ge1\) and \(G(p)=0\) for
\(p<0\).

We now bound the expectation of the squared clipping error
\((T_D-u)_+^2+(l-T_D)_+^2\). For a nonnegative random variable \(X\), we have \(\mathbb EX^2=\int_0^\infty2s\Pr(X>s)\,ds\).
Applying this identity to the two distances and using the two tail bounds
yields, for large \(m\),
\[
 \begin{aligned}
 \mathbb E(T_D-u)_+^2
 &\le S(u)\int_0^\infty2s\Bigl(1+\frac{s}{c_D+u}\Bigr)^{-\kappa}ds
   =\frac{2S(u)(c_D+u)^2}{(\kappa-1)(\kappa-2)},\\
 \mathbb E(l-T_D)_+^2
 &\le G(l)\int_0^\infty2se^{-\kappa s/(c_D+l)}\,ds
   =\frac{2G(l)(c_D+l)^2}{\kappa^2}.
 \end{aligned}
\]
For the first integral, substitute \(x=1+s/(c_D+u)\) and integrate
\(2(c_D+u)^2(x^{1-\kappa}-x^{-\kappa})\) from \(1\) to \(\infty\), using that
\(\kappa>2\) for large \(m\). For the second, substitute
\(x=\kappa s/(c_D+l)\) and use \(\int_0^\infty xe^{-x}\,dx=1\).

Finally, since the variance of \(T_D\) is \(V_D\), Chebyshev's inequality gives
\[
 G(l)+S(u)\le\Pr(|T_D-c_D|\ge L)\le\frac{V_D}{L^2}.
\]
As \(c_D+u=2c_D+L\), \(c_D+l=2c_D-L\), \(L=o(c_D)\) and \(\kappa\to\infty\),
adding the two estimates gives, for an absolute constant \(C\),
\[
 \mathbb E\bigl(T_D-[T_D]_{I_D}\bigr)^2
 \le C\,\frac{c_D^2}{\kappa^2}\bigl(G(l)+S(u)\bigr)
 \le C\Bigl(\frac{c_D}{\kappa L}\Bigr)^2V_D=o(V_D),
\]
where the last step uses \(\kappa L/c_D\to\infty\).
\end{proof}

\subsection{Orders above \texorpdfstring{\(m/2\)}{m/2}}\label{app:deviation}

\begin{proof}[Proof of Lemma~\ref{lem:threshold-moment}]
Since \(\Omega\) is increasing and \(E(p)\) grows with \(p\), we have \(T>p\)
if and only if \(E(p)\notin\Omega\), for \(0\le p<1\). Thus \(S(p)\) is the
probability that a random subset of \(J\) containing each coordinate
independently with probability \(p\) does not belong to \(\Omega\), and
\(S(p)=0\) for \(p\ge1\).

We first prove that \(S(u+v)\le S(u)S(v)\). If \(u+v\ge1\), the left side
vanishes. Suppose that \(u+v<1\), and let \(E_1\) and \(E_2\) be independent
random sets that contain each coordinate independently with probability
\(u\) and \(v\), respectively. Both sets are contained in \(E_1\cup E_2\).
Since \(\Omega\) is increasing, if \(E_1\) or \(E_2\) belonged to \(\Omega\),
then so would \(E_1\cup E_2\). Hence
\[
 \{E_1\cup E_2\notin\Omega\}\subseteq\{E_1\notin\Omega\}\cap\{E_2\notin\Omega\}.
\]
Each coordinate belongs to \(E_1\cup E_2\) with probability
\(1-(1-u)(1-v)=u+v-uv\), independently of the other coordinates, so the event
on the left has probability \(S(u+v-uv)\). By independence, the event on the
right has probability \(S(u)S(v)\). Since \(S\) is nonincreasing and
\(u+v-uv\le u+v\), we obtain \(S(u+v)\le S(u+v-uv)\le S(u)S(v)\).

We next bound the moments. Fix an integer \(k\ge1\). For \(\tau\ge0\), the set
of points \((t_1,\dots,t_k)\in[0,\infty)^k\) with \(t_1+\cdots+t_k<\tau\) has
volume \(\tau^k/k!\). With \(\tau=T\), a point \((t_1,\dots,t_k)\) lies in this set precisely when
\(T>t_1+\cdots+t_k\). Taking expectations and using Tonelli's theorem, we
obtain
\[
 \frac{\mathbb ET^k}{k!}
 =\int_{[0,\infty)^k}S(t_1+\cdots+t_k)\,dt_1\cdots dt_k .
\]
Applying the inequality \(S(u+v)\le S(u)S(v)\) \(k-1\) times gives
\[
 S(t_1+\cdots+t_k)\le S(t_1+\cdots+t_{k-1})\,S(t_k)
 \le\cdots\le\prod_{i=1}^kS(t_i).
\]
The integral of this product factors into \(k\) one-dimensional integrals, and
\(\int_0^\infty S(t)\,dt=\mathbb E\int_0^\infty\mathbf 1_{\{t<T\}}\,dt
=\mathbb ET=c\). Therefore
\[
 \frac{\mathbb ET^k}{k!}\le\prod_{i=1}^k\int_0^\infty S(t_i)\,dt_i=c^k .
\]
In particular, \(\Var T=\mathbb ET^2-c^2\le2c^2-c^2=c^2\).

Finally, we prove \eqref{eq:survival-power}. Here it is convenient to work
with the set \(R\) of received coordinates, which is the complement of the
erasure set. If \(R\subseteq R'\) and \(R^c\notin\Omega\), then
\((R')^c\subseteq R^c\), and therefore \((R')^c\notin\Omega\), since \(\Omega\)
is increasing. Thus the family of received sets \(R\) with \(R^c\notin\Omega\)
is increasing. When each coordinate is received independently with
probability \(q\in(0,1]\), this family has probability \(\mu_q=S(1-q)\). For
increasing families, \cite[Lem.~2.3]{eklstability} gives
\(\mu_{q^h}\le\mu_q^h\) for \(0<q<1\) and \(h\ge1\). Take \(q=1-p_0\) and
\(h=\log(1-p)/\log(1-p_0)\). Then \(h\ge1\), since \(p\ge p_0\), and
\(q^h=1-p\). Hence
\[
 S(p)=\mu_{q^h}\le\mu_q^h=S(p_0)^h\le S(p_0)^{p/p_0}.
\]
The last step uses \(0\le S(p_0)\le1\) and \(h\ge p/p_0\). The latter holds
because \(x\mapsto-\log(1-x)\) is convex on \([0,1)\) and vanishes at \(0\), so
that \(-\log(1-x)/x\) is nondecreasing on \((0,1)\).
\end{proof}

\begin{proof}[Proof of Lemma~\ref{lem:relative-sparse}]
For \(D\in\{A,B,C\}\), let \(Z_D=T_D/c_D\) be the normalized threshold, which
has mean one, and put \(v_D=\Var Z_D=V_D/c_D^2\). By
Lemma~\ref{lem:threshold-moment},
\begin{equation}\label{eq:normalized-moments}
 v_D\le1,\qquad \mathbb EZ_D^3\le6 .
\end{equation}

We first rewrite \eqref{eq:mid-var} in terms of the normalized thresholds.
Since \(c_C=d\), dividing the left side of \eqref{eq:mid-var} by \(d^2\) gives
\(v_C\). On the right side, the first two terms add up to
\(\Var((T_A+T_B)/2)\), and
\[
 \frac{T_A+T_B}{2d}=w_AZ_A+w_BZ_B,\qquad w_A=\frac{c_A}{2d},\quad
 w_B=\frac{c_B}{2d}.
\]
The weights satisfy \(w_A+w_B=1\), since \(c_A+c_B=2d\), and they tend to
\(1-\alpha\) and \(\alpha\) by \eqref{eq:sparse-spacing}. Using
\(w_A^2=w_A-w_Aw_B\) and \(w_B^2=w_B-w_Aw_B\), we obtain
\[
 \begin{aligned}
 \Var(w_AZ_A+w_BZ_B)
 &=w_A^2v_A+w_B^2v_B+2w_Aw_B\Cov(Z_A,Z_B)\\
 &=w_Av_A+w_Bv_B-w_Aw_B\Var(Z_A-Z_B),
 \end{aligned}
\]
and \(\Var(Z_A-Z_B)=\mathbb E(Z_A-Z_B)^2\), since \(Z_A-Z_B\) has mean zero.
For the last term in \eqref{eq:mid-var}, \eqref{eq:remainder-bounds} gives
\(J(T_A,T_B)\le T_B^3/3\). By \eqref{eq:normalized-moments} and \(c_B\le2d\),
it follows that \(\mathbb EJ(T_A,T_B)\le2c_B^3\le16d^3\). Altogether,
\begin{equation}\label{eq:normalized-midpoint}
 v_C\le w_Av_A+w_Bv_B-w_Aw_B\,\mathbb E(Z_A-Z_B)^2+16d.
\end{equation}

Now let \(v^\ast\) be the largest limit of \(v_C\) along sequences with
\(r/m\to\alpha\), that is,
\[
 v^\ast=\lim_{k\to\infty}\ \sup\bigl\{v_{C_{m,r}}:\ m\ge k,\
 |r/m-\alpha|\le1/k\bigr\}\in[0,1].
\]
It suffices to show that \(v^\ast=0\). Indeed, \(v_C\le v^\ast+o(1)\) along
every sequence with \(r/m\to\alpha\), and the same holds for
\(A=C_{m-1,r}\) and \(B=C_{m-1,r-1}\), whose order fractions \(r/(m-1)\) and
\((r-1)/(m-1)\) also tend to \(\alpha\).

Choose a sequence with \(r/m\to\alpha\) and \(v_C\to v^\ast\). Along this
sequence, \(\limsup v_A\le v^\ast\) and \(\limsup v_B\le v^\ast\). Moreover,
\(v_A\), \(v_B\) and \(\mathbb E(Z_A-Z_B)^2\le2(v_A+v_B)\) are bounded by
\eqref{eq:normalized-moments}. Consider a subsequence along which they
converge, to \(a\), \(b\) and \(e\), respectively. Since \(d\to0\), passing to
the limit in \eqref{eq:normalized-midpoint} gives
\[
 v^\ast\le(1-\alpha)a+\alpha b-\alpha(1-\alpha)e\le v^\ast-\alpha(1-\alpha)e,
\]
where the second step uses \(a,b\le v^\ast\). Hence \(e=0\), and the first
inequality becomes \((1-\alpha)(v^\ast-a)+\alpha(v^\ast-b)\le0\), which forces
\(a=b=v^\ast\). Since every subsequence has a further subsequence of this
kind, \(v_A\to v^\ast\), \(v_B\to v^\ast\) and \(\mathbb E(Z_A-Z_B)^2\to0\)
along the whole sequence.

Suppose now that \(v^\ast>0\). Since \(\mathbb EZ_A^2=1+v_A\le2\), and likewise
for \(Z_B\), the pairs \((Z_A,Z_B)\) are tight. Along a subsequence, they
therefore converge in distribution to a pair \((Z,Z')\), and \(Z'=Z\) almost
surely because \(Z_A-Z_B\to0\) in mean square. By
\eqref{eq:normalized-moments}, the squares \(Z_A^2\) are uniformly
integrable, so that \(\mathbb EZ=\lim\mathbb EZ_A=1\) and
\(\Var Z=\lim v_A=v^\ast>0\). In particular, \(Z\) is not almost surely
constant, and we can choose \(x>0\) with \(\Pr(Z=x)=0\) and
\(0<\Pr(Z\le x)<1\).

Put \(p=xc_A\) and \(q=xc_B\), so that \(0<p<q\), and consider the indicators
\[
 F=\mathbf 1_{\{T_A\le p\}}=\mathbf 1_{\{Z_A\le x\}},\qquad
 G=\mathbf 1_{\{T_B\le q\}}=\mathbf 1_{\{Z_B\le x\}}.
\]
Since \(\Pr(Z=x)=0\), along the subsequence the pair \((F,G)\) converges in
distribution to \((H,H)\), where \(H=\mathbf 1_{\{Z\le x\}}\) has positive
variance. As \(F\) and \(G\) take values in \(\{0,1\}\), their variances and
their covariance converge to \(\Var H\), so the correlation of \(F\) and \(G\)
tends to one.

On the other hand, \(F\) is a function of the erasure set \(E(p)\), and \(G\)
is a function of the erasure set \(E(q)\). Lemma~\ref{lem:windows} therefore
applies with \(f=F\) and \(g=G\), and \eqref{eq:window} and the
Cauchy--Schwarz inequality give
\[
 |\Cov(F,G)|
 \le\rho\sum_{S\ne\varnothing}\bigl|\widehat F_p(S)\bigr|\,\bigl|\widehat G_q(S)\bigr|
 \le\rho\sqrt{\Var F\,\Var G},\qquad
 \rho=\sqrt{\frac{p(1-q)}{q(1-p)}} .
\]
Since \(p,q\to0\) and \(p/q=c_A/c_B\to s\) by \eqref{eq:sparse-spacing}, the
correlation of \(F\) and \(G\) is at most \(\rho\to\sqrt s<1\). This
contradicts the previous paragraph, and therefore \(v^\ast=0\).
\end{proof}

\begin{proof}[Proof of Lemma~\ref{lem:sparse-upper}]
Fix \(D\in\{A,B\}\) and \(\eta>0\), write \(T=T_D\) and \(S(u)=\Pr(T>u)\) as in
Lemma~\ref{lem:threshold-moment}, and put \(w=(1+\eta)c_D\). On the event
\(\{T>w\}\), we have
\[
 T^2=w^2+\int_0^{T-w}2(w+u)\,du .
\]
For each \(u\ge0\), the integrand is present exactly when \(T>w+u\), an event
of probability \(S(w+u)\). Taking expectations and using
\(S(w+u)\le S(w)S(u)\) from Lemma~\ref{lem:threshold-moment}, we obtain
\[
 \begin{aligned}
 \mathbb E\bigl[T^2\mathbf 1_{\{T>w\}}\bigr]
 &=w^2S(w)+\int_0^\infty2(w+u)\,S(w+u)\,du\\
 &\le S(w)\Bigl(w^2+2w\int_0^\infty S(u)\,du+\int_0^\infty2u\,S(u)\,du\Bigr)
 =S(w)\bigl(w^2+2wc_D+\mathbb ET^2\bigr).
 \end{aligned}
\]
Since \(w=(1+\eta)c_D\) and \(\mathbb ET^2\le2c_D^2\) by
Lemma~\ref{lem:threshold-moment}, it suffices to show that
\(c_D^2S(w)=o(V_D)\).

Chebyshev's inequality alone gives only \(c_D^2S(w)\le V_D/\eta^2\), and we
improve it using \eqref{eq:survival-power}. Let \(p_0=(1+\eta/2)c_D\), halfway
between \(c_D\) and \(w\). The event \(\{T>p_0\}\) requires
\(T-c_D>\eta c_D/2\), so Chebyshev's inequality and
Lemma~\ref{lem:relative-sparse} give
\[
 S(p_0)\le\frac{4V_D}{\eta^2c_D^2}\longrightarrow0 .
\]
Since \(c_D\to0\) by \eqref{eq:sparse-spacing}, we have \(0<p_0<w<1\) for large
\(m\), and \eqref{eq:survival-power} gives \(S(w)\le S(p_0)^{w/p_0}\). The
exponent exceeds one by \(w/p_0-1=\eta/(2+\eta)\), and therefore
\[
 c_D^2S(w)\le c_D^2S(p_0)\,S(p_0)^{\eta/(2+\eta)}
 \le\frac4{\eta^2}\,V_D\,S(p_0)^{\eta/(2+\eta)}=o(V_D).
\]

We now bound \(\mathbb EJ(T_A,T_B)\). Since \(T_A\le T_B\),
\eqref{eq:remainder-bounds} gives
\[
 J(T_A,T_B)\le\tfrac13T_B^3\,\mathbf 1_{\{T_A<T_B^2\}} .
\]
We split the expectation according to whether \(T_B\le3d\) or \(T_B>3d\). On
the event \(\{T_B\le3d\}\), the right side is at most \(9d^3\), and it vanishes
unless \(T_A<9d^2\). Hence
\[
 \mathbb E\bigl[J(T_A,T_B)\mathbf 1_{\{T_B\le3d\}}\bigr]\le9d^3\Pr(T_A<9d^2).
\]
By \eqref{eq:sparse-spacing}, \(d\to0\) and \(c_A/d\to2(1-\alpha)>0\), so
\(9d^2\le c_A/2\) for large \(m\). Chebyshev's inequality then gives
\[
 \Pr(T_A<9d^2)\le\Pr\bigl(|T_A-c_A|\ge c_A/2\bigr)\le\frac{4V_A}{c_A^2},
\]
so this contribution is at most \(36d^3V_A/c_A^2=O(dV_A)\). On the event
\(\{T_B>3d\}\), we use \(J(T_A,T_B)\le T_B^3/3\le T_B^2\), which holds since
\(T_B\le1\). Moreover, \(3d\ge\tfrac32c_B\), since \(c_B=2d-c_A\le2d\). The
first part of the lemma, with \(D=B\) and \(\eta=1/2\), therefore gives
\[
 \mathbb E\bigl[J(T_A,T_B)\mathbf 1_{\{T_B>3d\}}\bigr]
 \le\mathbb E\bigl[T_B^2\mathbf 1_{\{T_B>3c_B/2\}}\bigr]=o(V_B).
\]
Adding the two contributions and using \(d\to0\), we obtain
\(\mathbb EJ(T_A,T_B)=o(V_A+V_B)\).
\end{proof}

\begin{proof}[Proof of Lemma~\ref{lem:sparse-projection}]
Let \(F\) be the indicator of the event that the bit at \(0\) cannot be decoded
in \(D\) from the nonzero coordinates outside \(E(p)\), viewed as a function of
the erasure mask at \(p\). Then \(F\) is increasing and \(h_D(p)=\mathbb E_pF\).
By Lemma~\ref{lem:endpoint-drops}, \(f\) is monotone. We apply
Lemma~\ref{lem:fourth-moment-projection} to \(f\) and to \(F\), and we first
find a suitable constant \(A_j\).

Every invertible linear map of \(\mathbb F_2^{m-1}\) preserves \(D\) and fixes
\(0\), so it preserves \(F\). It also preserves \(f\), since it permutes the
variables \(U_i\) and the erasure set \(E(p)\) together. A map that also fixes
a nonzero coordinate \(i\) therefore preserves the function \(B_i\) of
Lemma~\ref{lem:fourth-moment-projection}, for both \(f\) and \(F\). Hence it
suffices to find \(A_j\) such that \(\|Q\|_4\le A_j\|Q\|_2\) for every nonzero
polynomial \(Q\) of degree at most \(j\) on the nonzero coordinates other than
\(i\) that is invariant under the linear maps fixing \(i\). Let \(S\) and \(S'\)
be the random sets in Lemma~\ref{lem:overlap-fourth}, which contain at most
\(j\) coordinates each.

Suppose that \(|S\cap S'|=t\ge1\), and let \(x_1,\dots,x_k\in S\cap S'\) be a
largest family such that \(i,x_1,\dots,x_k\) are linearly independent. Every
vector in \(S\cap S'\) lies in the span of \(i,x_1,\dots,x_k\), since otherwise
it could be added to the family. This span has \(2^{k+1}\) elements, including
\(0\) and \(i\), which are not in \(S\cap S'\). Hence \(t\le2^{k+1}-2\), so that
\(k\ge1\), \(k\ge2\) if \(t\ge3\), and \(k\ge3\) if \(t\ge7\). That is,
\(k\ge r_t\).

Now fix \(k\ge1\). The number of ordered \(k\)-tuples \((x_1,\dots,x_k)\) such
that \(i,x_1,\dots,x_k\) are linearly independent is
\[
 N_k=\prod_{a=1}^k(n-2^a)\asymp n^k,
\]
since, given \(x_1,\dots,x_{a-1}\), the vector \(x_a\) can be any vector outside
the span of \(i,x_1,\dots,x_{a-1}\), which has \(2^a\) elements. Any two such
tuples are mapped to each other by an invertible linear map fixing \(i\):
extend \(i\) and each tuple to a basis of \(\mathbb F_2^{m-1}\), and map one
basis to the other. Such a map permutes the coordinates other than \(i\), and
hence the Fourier coefficients of \(Q\). Since \(Q\) is invariant, so is the
law of \(S\), and every tuple has the same probability of having all its
entries in \(S\). Multiplying this probability by \(N_k\) gives the expected
number of tuples with all entries in \(S\), which is at most \(j^k\) since
\(|S|\le j\). Hence every tuple has all its entries in \(S\) with probability at
most \(j^k/N_k\).

Condition on \(S'\). If \(|S\cap S'|=t\ge1\), then, by the rank bound above
with \(k=r_t\), the set \(S\) contains all entries of one of the at most
\(j^k\) tuples \((x_1,\dots,x_k)\) of elements of \(S'\) such that
\(i,x_1,\dots,x_k\) are linearly independent. Since \(S\) is independent of
\(S'\), a union bound over these tuples gives
\(\Pr(|S\cap S'|=t\mid S')\le j^{2k}/N_k\). Averaging over \(S'\), we obtain
\[
 \Pr(|S\cap S'|=t)\le\frac{j^{2r_t}}{N_{r_t}}=O(n^{-r_t}),
\]
where the implicit constant depends only on \(j\).

It remains to insert this bound in \eqref{eq:overlap-fourth}. Since \(S\) and
\(S'\) contain at most \(j\) coordinates each, their overlap has size at most
\(j\), and splitting the expectation according to this size gives
\[
 \mathbb E\,(p(1-p))^{-|S\cap S'|}
 =\sum_{t=0}^j\frac{\Pr(|S\cap S'|=t)}{(p(1-p))^t}
 \le1+\sum_{t=1}^j\frac{\Pr(|S\cap S'|=t)}{(p(1-p))^t},
\]
where we bounded the probability of an empty overlap by one. Recall that
\(j\) is fixed, so every constant that depends only on \(j\) is \(n^{o(1)}\).
For \(1\le t\le j\), the overlap has size \(t\) with probability
\(O(n^{-r_t})\), as shown above, and the assumption
\(p(1-p)=n^{-\beta+o(1)}\) gives \((p(1-p))^{-t}=n^{t\beta+o(1)}\), as
\(t\le j\). The \(t\)-th term of the sum is therefore at most
\(n^{t\beta-r_t+o(1)}\), and hence at most \(n^{L_j(\beta)+o(1)}\) by the
definition of \(L_j(\beta)\). The same bound holds for the term \(1\) in
front of the sum, because \(L_j(\beta)\ge0\). Adding the \(j+1\) terms and
multiplying by \(6^{2j}\), we obtain
\[
 \frac{\|Q\|_4^4}{\|Q\|_2^4}
 \le6^{2j}\,\mathbb E\,(p(1-p))^{-|S\cap S'|}
 \le6^{2j}(j+1)\,n^{L_j(\beta)+o(1)}=n^{L_j(\beta)+o(1)} .
\]
Taking fourth roots gives \(\|Q\|_4\le n^{L_j(\beta)/4+o(1)}\|Q\|_2\), so we
can take \(A_j^2=n^{L_j(\beta)/2+o(1)}\) in
Lemma~\ref{lem:fourth-moment-projection}.

By Lemma~\ref{lem:endpoint-drops},
\(\sum_{|S|=1}\widehat f_p(S)^2\le p(1-p)/\ell=n^{-1-\beta+o(1)}\).
Lemma~\ref{lem:fourth-moment-projection} therefore gives
\[
 \|P_{1:j+1}f\|_2^2\le A_j^2\,n^{-(1+\beta)/2+o(1)}\sqrt{\Var f}
 =n^{(L_j(\beta)-1-\beta)/2+o(1)}\sqrt{\Var f},
\]
which is \eqref{eq:sparse-threshold-proj}.

Suppose now that \(L_j(\beta)<1-\beta\), and put
\[
 e=p(1-p)\,h_D'(p),\qquad w=h_D(p)\bigl(1-h_D(p)\bigr)=\Var_pF .
\]
Since \(F\) is increasing, \(B_i=F(x^{i\to1})-F(x^{i\to0})\) is the indicator
that changing bit \(i\) of the mask changes the value of \(F\). The
Margulis--Russo formula~\cite{margulis,russo} gives
\(h_D'(p)=\sum_i\mathbb E_pB_i\). The means \(\mathbb E_pB_i\) do not depend on
\(i\), since \(F\) is invariant under the linear maps, which act transitively
on the nonzero coordinates. As in the proof of
Lemma~\ref{lem:fourth-moment-projection},
\(|\widehat F_p(\{i\})|=\sqrt{p(1-p)}\,\mathbb E_pB_i\), and therefore
\[
 \sum_{|S|=1}\widehat F_p(S)^2=p(1-p)\,\ell\,\Bigl(\frac{h_D'(p)}{\ell}\Bigr)^2
 =\frac{e^2}{\ell\,p(1-p)} .
\]
Moreover, \(B_i^2=B_i\), and, as in that proof,
\[
 B_i=\frac1{\sqrt{p(1-p)}}\sum_{S\ni i}\widehat F_p(S)\,\chi^p_{S\setminus\{i\}} .
\]
Hence Parseval's identity gives
\[
 e=p(1-p)\sum_i\mathbb E_pB_i^2=\sum_i\sum_{S\ni i}\widehat F_p(S)^2
 =\sum_{S\ne\varnothing}|S|\,\widehat F_p(S)^2,\qquad
 w=\sum_{S\ne\varnothing}\widehat F_p(S)^2 .
\]
Lemma~\ref{lem:fourth-moment-projection} and \(w\le1\) give
\[
 \|P_{1:j+1}F\|_2^2\le A_j^2\Bigl(\frac{e^2w}{\ell\,p(1-p)}\Bigr)^{1/2}
 \le\varepsilon_ne,\qquad
 \varepsilon_n=\frac{A_j^2}{\sqrt{\ell\,p(1-p)}}=n^{(L_j(\beta)-1+\beta)/2+o(1)},
\]
and \(\varepsilon_n\to0\) since \(L_j(\beta)<1-\beta\). Hence the terms with
\(|S|\ge j+2\) contribute at least \(w-\varepsilon_ne\) to the sum for \(w\),
and each of them is counted at least \(j+2\) times in the sum for \(e\).
Therefore
\[
 e\ge(j+2)(w-\varepsilon_ne),\qquad\text{that is,}\qquad
 e\ge\frac{j+2}{1+(j+2)\varepsilon_n}\,w=(j+2-o(1))\,w,
\]
which is \eqref{eq:sparse-slope}. Finally, the constants above depend only on
\(j\), and \(p\) enters only through \(p(1-p)\), which proves the last claim.
\end{proof}

\subsection{A uniform variance bound over all orders}\label{app:parameters}

\begin{proof}[Proof of Lemma~\ref{lem:parameters}]
Since \(0<s<1\), we have \(0<u<1\), and the choice of \(K\) gives
\(K-1<u^{-2}\le K\); in particular, \(K\ge2\). Since \(\sqrt s=(1-u)/(1+u)\)
and \(\alpha=1/(1+s)\),
\[
 \alpha=\frac{(1+u)^2}{2(1+u^2)},\qquad 1-\alpha=\frac{(1-u)^2}{2(1+u^2)},
\]
so that the two coefficients in \eqref{eq:cutoff-contraction} are
\(1/\sqrt{1+u^2}\) and \(\sqrt{1-u^2}/\sqrt{1+u^2}\). Writing
\(Q=(s/z)^{K/2}/(1-z)\), we see that \eqref{eq:cutoff-contraction} is
equivalent to
\[
 \sqrt{1-u^2}\,Q<\sqrt{1+u^2}-1=\frac{u^2}{\sqrt{1+u^2}+1} .
\]
Since \(\sqrt{1-u^2}\,(\sqrt{1+u^2}+1)\le2\), it suffices to show that
\(Q<u^2/2\).

The series \(\log\frac{1+u}{1-u}=2(u+u^3/3+u^5/5+\cdots)\) gives
\(\log(1/s)=2\log\frac{1+u}{1-u}\ge4u+u^3\), and hence
\(\log(s/z)\le-3u-u^3<0\). In particular, \(s<z<1\), and, as \(K\ge u^{-2}\),
\[
 \Bigl(\frac sz\Bigr)^{K/2}\le\exp\Bigl(-\frac{3u+u^3}{2u^2}\Bigr)
 =e^{-3/(2u)}e^{-u/2} .
\]
Moreover, \(1-z=2e^{-u/2}\sinh(u/2)\ge ue^{-u/2}\). Dividing the two bounds
and using \(xe^{-x}\le e^{-1}\) for \(x>0\), we obtain
\[
 \frac{2Q}{u^2}\le\frac2{u^3}\,e^{-3/(2u)}
 =16\Bigl(\frac1{2u}\,e^{-1/(2u)}\Bigr)^3\le16e^{-3}<1 ,
\]
which proves \eqref{eq:cutoff-contraction}.

It remains to show that \(L_{K-2}(\beta)<\beta/2\), since \(\beta/2<1-\beta\)
for \(\beta<2/3\). As \(\beta>0\), this amounts to \((t-\tfrac12)\beta<r_t\)
for \(1\le t\le K-2\). We claim that
\[
 \beta\log2\le1-2\sqrt{\alpha(1-\alpha)}=\frac{2u^2}{1+u^2} .
\]
The equality follows from the formulas for \(\alpha\) and \(1-\alpha\) above.
For the inequality, recall that
\(\beta\log2=\alpha\log(2\alpha)+(1-\alpha)\log(2(1-\alpha))\). As functions
of \(\alpha\), both sides vanish at \(\alpha=1/2\) together with their first
derivatives, and their second derivatives are \(1/(\alpha(1-\alpha))\) and
\(1/(2[\alpha(1-\alpha)]^{3/2})\). The second is at least the first because
\(2\sqrt{\alpha(1-\alpha)}\le1\), and integrating twice from \(1/2\) proves
the claim. Now let \(1\le t\le K-2\). Then \(t+1<u^{-2}\), and the claim gives
\[
 \beta\log2\le\frac2{1+u^{-2}}<\frac2{t+2} .
\]
If \(t\le2\), then \(r_t=1\) and \((t-\tfrac12)\beta\le\tfrac32\beta<1\), as
\(\beta<2/3\). If \(3\le t\le6\), then \(r_t=2\) and, since
\((2t-1)/(t+2)\) is increasing in \(t\) and \(\log2>11/16\),
\[
 \Bigl(t-\frac12\Bigr)\beta<\frac{2t-1}{(t+2)\log2}\le\frac{11}{8\log2}<2 .
\]
If \(t\ge7\), then \(r_t=3\) and \((t-\tfrac12)\beta<t\beta<2/\log2<3\).
\end{proof}

\begin{proof}[Proof of Lemma~\ref{lem:uniformvariance}]
Suppose, to the contrary, that \(M_m>\theta M_{m-1}+1\) for infinitely many
\(m\). For each such \(m\), choose an order \(r<m\) with
\(M_m=V_{m,r}/W_{m,r}\). Since \(V_{m,r}=V_{m,m-1-r}\) and
\(t_{m,r}=t_{m,m-1-r}\), we may take \(r\ge(m-1)/2\). Passing to a
subsequence, we may also assume that \(r/m\to\alpha\in[1/2,1]\). Write
\(C=C_{m,r}\), \(\beta=1-h_2(\alpha)\) and \(n=2^{m-1}\).

We first estimate the weight \(W_C=W_{m,r}\). Since
\((r/m)^r(1-r/m)^{m-r}=2^{-mh_2(r/m)}\), the number
\[
 2^{m(1-h_2(r/m))}\,\pi_{m,r}
 =\binom mr\Bigl(\frac rm\Bigr)^r\Bigl(1-\frac rm\Bigr)^{m-r}
\]
is the probability that a binomial random variable with parameters \(m\) and
\(r/m\) equals its mean \(r\). This is its most likely value, so this
probability lies between \(1/(m+1)\) and one. As \(h_2(r/m)\to h_2(\alpha)\),
\(2^m=2n\) and \(m+1=n^{o(1)}\), it follows that \(\pi_{m,r}=n^{-\beta+o(1)}\).
Moreover, \(t_{m,r}=(1-r/m)\pi_{m,r}\) with \(1/m\le1-r/m\le1\), so that
\(t_{m,r}=n^{-\beta+o(1)}\) as well, and
\[
 W_C=2^{-(1-\epsilon)m}\sqrt{t_{m,r}}=n^{-1+\epsilon-\beta/2+o(1)} .
\]

Suppose first that \(\beta\ge2/3\), which includes the case \(\alpha=1\). The
mean of \(T_C\) is \(c_C=1-R_{m,r}=\sum_{j>r}\pi_{m,j}\). For \(j\ge r\), we
have \(\pi_{m,j+1}/\pi_{m,j}=(m-j)/(j+1)\le1\), since \(r\ge(m-1)/2\). Hence
each of the at most \(m\) terms of this sum is at most \(\pi_{m,r}\), and
\(c_C\le m\pi_{m,r}\). By Lemma~\ref{lem:threshold-moment}, \(V_C\le c_C^2\),
and therefore
\[
 M_m=\frac{V_C}{W_C}\le\frac{m^2\pi_{m,r}^2}{W_C}
 =n^{1-\epsilon-3\beta/2+o(1)}\le n^{-\epsilon+o(1)} .
\]
Thus \(M_m\to0\), and \(M_m\le1\le\theta M_{m-1}+1\) for large \(m\) on the
subsequence.

Suppose now that \(\beta<2/3\). Then \(\alpha<1\), so that \(1\le r\le m-2\)
for large \(m\). Hence \(A=C_{m-1,r}\) and \(B=C_{m-1,r-1}\) appear in the
maximum defining \(M_{m-1}\), and, with \(W_A=W_{m-1,r}\) and
\(W_B=W_{m-1,r-1}\),
\[
 V_A\le M_{m-1}W_A,\qquad V_B\le M_{m-1}W_B,\qquad
 \sqrt{V_AV_B}\le M_{m-1}\sqrt{W_AW_B}.
\]
By the definitions of \(t_{m,r}\) and \(W_{m,r}\), the ratios
\(a=W_A/W_C\) and \(b=W_B/W_C\) satisfy
\[
 \begin{aligned}
 a&=2^{1-\epsilon}\sqrt{\frac{2\binom{m-2}{r}}{\binom{m-1}{r}}}
 =2^{1-\epsilon}\sqrt{\frac{2(m-1-r)}{m-1}}
 \longrightarrow2^{1-\epsilon}\sqrt{2(1-\alpha)},\\
 b&=2^{1-\epsilon}\sqrt{\frac{2\binom{m-2}{r-1}}{\binom{m-1}{r}}}
 =2^{1-\epsilon}\sqrt{\frac{2r}{m-1}}
 \longrightarrow2^{1-\epsilon}\sqrt{2\alpha}.
 \end{aligned}
\]

If \(\alpha=1/2\), then \(\beta=0\) and \(a,b\to2^{1-\epsilon}\). Dividing the
bound of Lemma~\ref{lem:central} by \(W_C=n^{-1+\epsilon+o(1)}\), we obtain
\[
 M_m\le\bigl(\tfrac14+o(1)\bigr)(a+b)\,M_{m-1}+n^{-\epsilon+o(1)}
 =\bigl(2^{-\epsilon}+o(1)\bigr)M_{m-1}+o(1).
\]
Since \(2^{-\epsilon}<\theta\), this gives \(M_m\le\theta M_{m-1}+1\) for large
\(m\) on the subsequence.

If \(1/2<\alpha<1\), let \(s\), \(K\) and \(z\) be as in
Lemma~\ref{lem:parameters}, and put \(Q=(s/z)^{K/2}/(1-z)\). By that lemma,
\(L_{K-2}(\beta)<\beta/2<1-\beta\), so Lemma~\ref{lem:deviation} applies, and
its exponent satisfies \(\lambda=1+\beta-L_{K-2}(\beta)>1+\beta/2\). By the
limits of \(a\) and \(b\),
\[
 \frac{a+b}4\longrightarrow2^{-\epsilon}\,\frac{\sqrt{1-\alpha}+\sqrt\alpha}{\sqrt2},
 \qquad
 \frac{\sqrt{ab}}2\longrightarrow2^{-\epsilon}\,[4\alpha(1-\alpha)]^{1/4}.
\]
Hence \((a+b)/4+Q\sqrt{ab}/2\) tends to \(2^{-\epsilon}\) times the left side of
\eqref{eq:cutoff-contraction}, which is less than \(2^{-\epsilon}<\theta\).
Since \(a+b\) is bounded, we can fix \(0<\delta<\epsilon\) so small that
\((1/4+\delta)(a+b)+Q\sqrt{ab}/2<\theta\) for large \(m\). Dividing
\eqref{eq:deviation-rec} by \(W_C\) and using the bounds on \(V_A\), \(V_B\) and
\(\sqrt{V_AV_B}\) above, we obtain
\(M_m\le\theta M_{m-1}+n^{-\lambda+\delta}/W_C\) for large \(m\) on the
subsequence. Since \(\lambda>1+\beta/2\) and \(\delta<\epsilon\),
\[
 \frac{n^{-\lambda+\delta}}{W_C}=n^{-\lambda+1-\epsilon+\beta/2+\delta+o(1)}
 \le n^{-\epsilon+\delta+o(1)}\longrightarrow0,
\]
and therefore \(M_m\le\theta M_{m-1}+1\) for large \(m\) on the subsequence.

Thus, in all cases, \(M_m\le\theta M_{m-1}+1\) for all large \(m\) on the
subsequence, which is a contradiction and concludes the proof.
\end{proof}
\end{document}